\documentclass[longauth]{aa}
\usepackage[varg]{txfonts}
\usepackage{graphicx}

\usepackage{natbib}
\bibpunct{(}{)}{;}{a}{}{,}
\usepackage[colorlinks,linkcolor=blue,urlcolor=blue,citecolor=blue]{hyperref}
\usepackage{threeparttablex}
\usepackage{longtable}
\usepackage{lscape}
\usepackage{bm}
\usepackage{verbatim}
\usepackage{makecell}
\usepackage{caption}
\usepackage{subcaption}
\usepackage{multirow}
\usepackage{booktabs}
\usepackage{threeparttable}
\usepackage{colortbl}
\usepackage{dblfloatfix}

\usepackage{orcidlink}
\usepackage{txfonts}
\usepackage{capt-of}

\usepackage{xcolor}
\definecolor{myred}{RGB}{255,0,0}
\definecolor{myblue}{RGB}{51,153,255}
\definecolor{myteal}{RGB}{0,179,179}
\definecolor{mypurple}{RGB}{153,51,255}

\usepackage{tikz}
\usetikzlibrary{shapes, positioning, patterns,arrows.meta}

\begin{document} 

\title{Constraining the Radio Spectral Energy Distribution of Active and Star-forming Galaxies in the COSMOS field\thanks{The RxAGN and HSFG catalogues are only available in electronic form at the CDS via anonymous ftp to cdsarc.u-strasbg.fr (130.79.128.5) or via \url{http://cdsarc.u-strasbg.fr/viz-bin/qcat?J/A+A/XXX/AXXX}}}

\author{
Loukas Doukas\inst{\ref{noa}, \ref{uniThes}}\orcidlink{0009-0003-3640-1551},
Eleni Vardoulaki\inst{\ref{noa}, \ref{TLS}}\orcidlink{0000-0002-4437-1773},
Timothy Shimwell\inst{\ref{ASTRON}, \ref{Leiden}},
Shuowen Jin\inst{\ref{DAWN}, \ref{DTU}}\orcidlink{0000-0002-8412-7951},
Krešimir Tisanić\inst{\ref{Independent}}\orcidlink{0000-0001-6382-4937},
Mark T. Sargent\inst{\ref{EPFL}}\orcidlink{0000-0003-1033-9684},
Leah K. Morabito\inst{\ref{Durham}, \ref{ICC}}\orcidlink{0000-0003-0487-6651},
Frank Bertoldi\inst{\ref{BONN}}\orcidlink{0000-0002-1707-1775},
Rafael C. Arango Toro\inst{\ref{CNRS}}\orcidlink{0000-0002-0569-5222},
Andreas L. Faisst\inst{\ref{Caltech}}\orcidlink{0000-0002-9382-9832},
Alexis Finoguenov\inst{\ref{Helsinki}}\orcidlink{0000-0002-4606-5403},
Ghassem Gozaliasl\inst{\ref{Helsinki}, \ref{Aalto}}\orcidlink{0000-0002-0236-919X},
Anton M. Koekemoer\inst{\ref{STSI}}\orcidlink{0000-0002-6610-2048},
Katarzyna Małek\inst{\ref{NCNR}}\orcidlink{0000-0003-3080-9778},
Ezequiel Treister\inst{\ref{Alta}}\orcidlink{0000-0001-7568-6412},
Wuji Wang\inst{\ref{Caltech}}\orcidlink{0000-0002-7964-6749}
}

\authorrunning{Doukas et al.}

\titlerunning{Multi-frequency Radio SEDs in COSMOS}

\institute{
Institute of Astronomy, Astrophysics, Space Applications and Remote Sensing, National Observatory Athens, Hill of the Nymphs, Athens, Greece\\
\email{l.doukas@noa.gr}
\label{noa}
\and
Department of Physics, School of Sciences, University of Thessaly, 3rd Km Old National Road Lamia--Athens, 35100 Lamia, Greece
\label{uniThes}
\and
Th\"{u}ringer Landessternwarte Tautenburg, DE
\label{TLS}
\and
ASTRON, Netherlands Institute for Radio Astronomy, Oude Hoogeveensedijk 4, 7991 PD Dwingeloo, The Netherlands
\label{ASTRON}
\and
Leiden Observatory, Leiden University, PO Box 9513, 2300 RA Leiden, The Netherlands
\label{Leiden}
\and
Cosmic Dawn Center (DAWN), Denmark
\label{DAWN}
\and
DTU Space, Technical University of Denmark, Elektrovej 327, 2800 Kgs. Lyngby, Denmark
\label{DTU}
\and
Independent Researcher
\label{Independent}
\and
Institute of Physics, Laboratory of Astrophysics, École Polytechnique Fédérale de Lausanne (EPFL), 1290 Sauverny, Switzerland
\label{EPFL}
\and
Centre for Extragalactic Astronomy, Department of Physics, Durham University, Durham DH1 3LE, UK
\label{Durham}
\and
Institute for Computational Cosmology, Department of Physics, Durham University, Durham DH1 3LE, UK
\label{ICC}
\and
Argelander-Institut für Astronomie, Universität Bonn, Auf dem Hügel 71, 53121 Bonn, Germany
\label{BONN}
\and
Institut d’Astrophysique de Paris, UMR 7095, CNRS, Sorbonne Université, 98 bis boulevard Arago, F-75014 Paris, France
\label{CNRS}
\and
Caltech/IPAC, MS314-6, 1200 E. California Boulevard, Pasadena, CA 91125, USA
\label{Caltech}
\and
Department of Physics, Faculty of Science, University of Helsinki, Helsinki FI-00014, Finland
\label{Helsinki}
\and
Department of Computer Science, Aalto University, PO Box 15400, Espoo FI-00 076, Finland
\label{Aalto}
\and
Space Telescope Science Institute, 3700 San Martin Drive, Baltimore, MD 21218, USA
\label{STSI}
\and
National Centre for Nuclear Research, Pasteura 7, 093 Warsaw, Poland
\label{NCNR}
\and
Instituto de Alta Investigaci\'on, Universidad de Tarapac\'a, Casilla 7D, Arica, Chile
\label{Alta}
}
\date{Received ; accepted x xx, xxxx}

 \abstract{
We construct the average radio spectral energy distribution (RSED) for active galactic nuclei (AGN) and star-forming galaxies (SFGs) in the COSMOS field, using new LOFAR observations at 144\,MHz, with a median rms of $\sim100\,\mu$Jy\,beam$^{-1}$ and an angular resolution of $15^{\prime\prime}\times6^{\prime\prime}$, together with multi-frequency radio observations from GMRT at 325 and 610 MHz and the VLA-COSMOS surveys at 1.4 and 3\,GHz. The AGN sample comprises radio-excess AGN (RxAGN), selected via excess radio emission relative to star formation, within $0 \leq z \leq 4$ and $24 \leq \log_{10}(L_{1.4\,\mathrm{GHz}}\, [\mathrm{W\,Hz^{-1}}]) \leq 26$, while the SFG sample consists of highly star-forming galaxies (HSFGs) with ${\rm SFR} \geq 100\,M_\odot\, {\rm yr}^{-1}$ in the redshift range $0.3 \leq z \leq 4$. We construct a value-added 144\,MHz source catalogue, classifying sources as resolved or unresolved relative to the synthesised beam. Flux densities are normalised at fixed rest-frame frequencies of $\nu = 5.4$ GHz for RxAGN and $\nu = 5.7$ GHz for HSFGs, via source-by-source interpolation between the 1.4 and 3\,GHz measurements. The normalised flux densities ($S_\nu \propto \nu^{-\alpha}$) are fitted with a broken power-law (BPL) model, with break frequencies $\nu_{\rm b} = 4.0^{+0.5}_{-0.5}$\,GHz and $3.6^{+1.1}_{-0.6}$\,GHz for RxAGN and HSFGs, respectively. We measure ${\alpha_1 = 0.24 \pm 0.15}$ and ${\alpha_2 = 1.14 \pm 0.22}$ for RxAGN, and ${\alpha_1 = 0.49 \pm 0.07}$ and ${\alpha_2 = 0.90 \pm 0.13}$ for HSFGs, below and above $\nu_{\rm b}$ respectively. The BPL model provides a statistically better description of the radio SEDs than a single power-law (SPL), with $\alpha_{\rm SPL} = 0.62 \pm 0.04$ for HSFGs and $\alpha_{\rm SPL} = 0.75 \pm 0.09$ for RxAGN. For the SFG population, we investigate the infrared--radio correlation (IRRC) at rest-frame 1.4\,GHz, deriving $q_{\mathrm{TIR}}(z)=q_{0}(1+z)^{-\beta}$ with $q_{0}=2.62\pm0.04$ and $\beta=0.24\pm0.03$. These results highlight the importance of low-frequency radio data for disentangling synchrotron curvature from absorption effects and for distinguishing AGN-driven from SF-related radio emission. Future circular-beam corrections, 60\,MHz data and next-generation facilities such as the Square Kilometre Array (SKA) will further improve the accuracy of the derived radio SEDs.

}

   \keywords{galaxies: evolution – galaxies: active – galaxies: high-redshift – radio continuum: galaxies – galaxies: star formation – surveys – catalogues
               }

   \maketitle

\section{Introduction}
\label{sec:intro}

Radio continuum observations across a broad range of frequencies constitute a fundamental tool for constraining galaxy spectral energy distributions (SEDs), providing a dust-independent probe of star formation rates (SFRs) in distant galaxies and active galactic nuclei (AGN) activity \citep{Condon1992, Seymour2008, Padovani2016}. This makes them key to understanding how star formation and black-hole growth contribute to galaxy evolution. At radio frequencies, galaxy SEDs reveal the physical mechanisms driving the emission, including synchrotron radiation from cosmic-ray electrons accelerated in supernova remnants and relativistic jets associated with AGN activity \citep{Urry1995}.

While a single power-law (SPL) model with $\alpha \simeq 0.7-0.8$ has traditionally been adopted to describe galaxy radio spectra \citep{Condon1984, Condon1992, Ibar2009, Magnelli2015, Delhaize2017}, modern radio-SED (RSED) studies show that an SPL is often insufficient \citep{Clemens2008, Murphy2011, Leroy2011, CalistroRivera2017, Tabatabaei2017, Galvin2018, An2021, Kerrison2024}. The observed deviations include low-frequency turnovers attributable to absorption processes (free--free absorption or synchrotron self-absorption) and high-frequency steepening due to synchrotron ageing and radiative losses \citep{Kardashev1962dec, Pacholczyk1970, JaffePerola1973, Condon1992}. Accurately constraining this shape is important for K-corrections, rest-frame luminosities and SFR measurements \citep{CalistroRivera2017}, as well as for the infrared--radio correlation (IRRC), quantified through $q_\mathrm{TIR}$, which may also serve as a diagnostic of the relative contributions of star formation and AGN activity across cosmic time \citep{Helou1985, Sargent2010, Magnelli2015, Delhaize2017, DelMoro2013, Delvecchio2017, Delvecchio2021, Peluso2026}.

\begin{figure*}[t]
    \centering
    \includegraphics[width=0.95\textwidth]{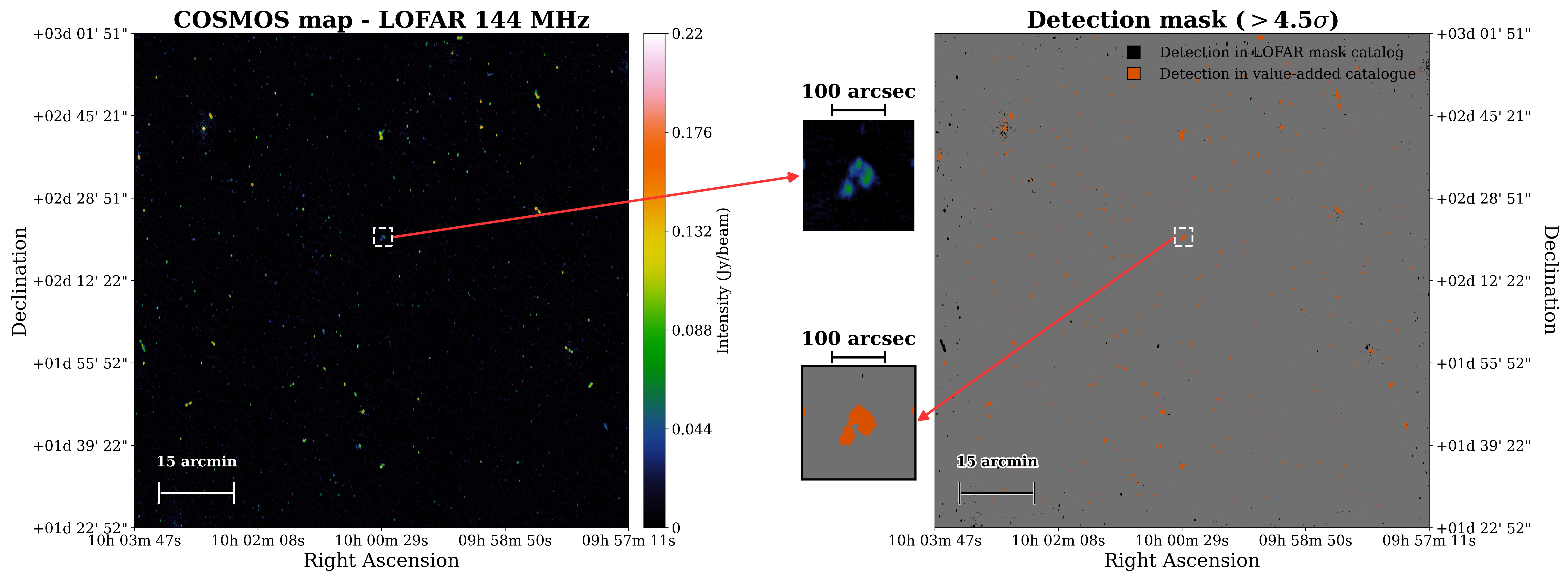}
    \caption{LOFAR 144\,MHz mosaic of the COSMOS field and the corresponding detection mask used for source extraction. Left: intensity map of the field in Jy\,beam$^{-1}$, shown with a logarithmic colour scale. Right: detection mask constructed using a threshold of $>4.5\sigma$, where black regions mark detections included in the LOFAR mask catalogue only and orange regions mark sources that are also included in the 144\,MHz value-added catalogue. The grey background indicates areas below the detection threshold. Both panels are shown in equatorial coordinates (scale bar: 15 arcmin). Insets: zoom-in of the same region for the intensity map (top) and detection mask (bottom).}
    \label{fig:lofar144_map}
\end{figure*}

The Cosmic Evolution Survey (COSMOS) field is particularly well suited for studies of radio SEDs, owing to its deep multi-wavelength coverage, extensive redshift information and robust source classifications, which enable reliable sample selection \citep{Scoville2007, Laigle2016}. Previous studies in this field by \citet{tisanic2019} and \citet{tisanic2020} analysed the radio SEDs of highly star-forming galaxies (HSFGs) and radio-excess AGN (RxAGN), respectively, using data spanning 325\,MHz to 3\,GHz. The HSFGs were selected based on infrared-derived SFRs, with $\mathrm{SFR}_{\rm IR}\ge100\,M_\odot\,\mathrm{yr}^{-1}$, while the RxAGN were defined following \citet{Delvecchio2017} as sources with radio emission in excess of that expected from star formation. Both studies found that a broken power-law (BPL) model provides a better description than an SPL, with spectral steepening above a rest-frame break frequency of $\nu_{\rm b}=4.3\pm0.6\,\mathrm{GHz}$ for HSFGs and $\nu_{\rm b}=4.0\pm0.2\,\mathrm{GHz}$ for RxAGN. However, because both analyses were limited to frequencies above 325\,MHz, the low-frequency spectral behaviour, where absorption processes and the synchrotron injection spectrum are the most relevant, remained poorly constrained.

In this work, we incorporate new International LOFAR Telescope \citep[ILT;][]{vanHaarlem2013} observations at 144\,MHz from project DDT19\_002 (PI: E.~Vardoulaki). The observations were reduced following the direction-dependent calibration strategy developed for the LOFAR Two-metre Sky Survey \citep[LoTSS;][]{Shimwell2019, Shimwell2022}. These data enable, for the first time in the COSMOS field, a constraint on the low-frequency spectral behaviour of both populations, extending the rest-frame coverage into the frequency regime where absorption processes are expected to shape the observed emission. Combined with Giant Metrewave Radio Telescope (GMRT) catalogues at 325 and 610\,MHz \citep{tisanic2019} and VLA-COSMOS (Very Large Array) catalogues at 1.4 and 3\,GHz \citep{Schinnerer2010, Smolcic2017a}, and applying redshift, radio-luminosity and star-formation activity criteria consistent with previous HSFG and RxAGN studies \citep{tisanic2019,tisanic2020}, we examine their impact on the derived spectral indices, assess whether BPL models provide a better fit to the RSEDs and quantify the resulting changes in the $q_{\mathrm{TIR}}$ values. Building on their results, we likewise adopt the BPL as our primary spectral model and compare it against alternative descriptions of the radio SEDs.

In Sect.~\ref{sec:datasample}, we present the radio observations in the COSMOS field and the construction of the LOFAR value-added catalogue. We also outline the definition of the RxAGN and HSFGs samples. Sect.~\ref{sec:analysis} details the methodology for computing the average radio SEDs (normalisation and spectral fitting) and presents the results, while Sect.~\ref{sec:discussion} discusses their implications. Sect.~\ref{sec:conclusions} summarises our main findings and outlines future prospects. Throughout this work, we adopt the convention $S_\nu \propto \nu^{-\alpha}$, where $\alpha$ denotes the spectral slope. We adopt a flat $\Lambda$CDM cosmology with $\Omega_{\mathrm{M}} = 0.3$, $\Omega_{\Lambda} = 0.7$, and $H_0 = 70$\,km\,s$^{-1}$\,Mpc$^{-1}$.

\section{Data and Sample}
\label{sec:datasample}

\begin{table*}[h!]
\begin{center}
\caption{Overview of the radio datasets used in this work, including telescope, survey, total observing time, central observing frequency, beam size, rms noise and corresponding references.}
\label{tab:RadioData_image}
\scalebox{0.8}{
\renewcommand{\arraystretch}{1.5}
\begin{tabular}[t]{c c c c c c c}
\hline
Telescope & Survey & Total time & Central Frequency & Beam Size & $\sigma$ rms noise & Reference \\
 &  & (h) & (MHz) & (arcsec) & ($\mu$Jy~beam$^{-1}$) &  \\
\hline
LOFAR & DDT19\_002 (PI: E. Vardoulaki) & 48 & 144 & $15.0^{\prime\prime} \times 6.0^{\prime\prime}$ & 100 & Vardoulaki et al. (in prep.) \\
GMRT & 07SCB01 (PI: S. Croft) & 45 & 325 & $10.8^{\prime\prime} \times 9.5^{\prime\prime}$ & 97 & \citep{tisanic2019} \\
GMRT & 11HRK01 (PI: H. R. Kl\"{o}ckner) & 86 & 610 & $5.6^{\prime\prime} \times 3.9^{\prime\prime}$ & 39 & \citep{tisanic2019} \\
VLA & COSMOS 1.4 GHz LP & 240 & 1400 & $1.5^{\prime\prime} \times 1.4^{\prime\prime}$ & 10--15 & \citep{Schinnerer2007} \\
VLA & COSMOS 1.4 GHz DP & 58 & 1400 & $2.5^{\prime\prime} \times 2.5^{\prime\prime}$ & 12 & \citep{Schinnerer2010} \\
VLA & COSMOS 3 GHz LP & 384 & 3000 & $0.75^{\prime\prime} \times 0.75^{\prime\prime}$ & 2.3 & \citep{Smolcic2017b} \\
\hline
\end{tabular}
}
\end{center}
\end{table*}

\subsection{Radio observations in the COSMOS field}\label{sec:radio_data}

\subsubsection{LOFAR 144\,MHz}\label{sec:lofar}
We use LOFAR High Band Antenna (HBA) observations of the COSMOS field (project DDT19\_002; PI: E. Vardoulaki), processed using only the Dutch LOFAR HBA array (62 stations: 48 core, 14 remote). The dataset consists of 48\,h of observations (12 blocks of 4\,h) in a single pointing, covering 120--168\,MHz, with an effective central frequency of 144\,MHz. We processed the data following the strategy adopted for the LoTSS Deep Fields \citep{Tasse2021} and LoTSS surveys \citep{Shimwell2017, Shimwell2019, Shimwell2022}. We first processed them with the LOFAR Initial Calibration pipeline (\textsc{LINC}), which corrects direction-independent instrumental effects, including the bandpass, station clock and phase offsets, and performs calibration against a TGSS Alternative Data Release sky model \citep[TGSS-ADR;][]{Intema2017}. The data were then further processed with the DDF-pipeline \citep{Smirnov2015, Tasse2018} to correct for direction-dependent ionospheric and beam-model errors. This step performs direction-dependent self-calibration by splitting the field into 45 facets and deriving phase and amplitude corrections, which are applied during imaging.

This procedure produced a final 144\,MHz image (see Fig.~\ref{fig:lofar144_map}) with a synthesised beam of $15^{\prime\prime}\times6^{\prime\prime}$ and a median rms noise of $\sim100\,\mu$Jy\,beam$^{-1}$. The observations cover a field of view of $68.37\,\mathrm{deg}^2$, while the source extraction was performed over the $2.6\,\mathrm{deg}^2$ COSMOS field to match the 3\,GHz data. To identify extended and blended sources, we constructed a value-added 144\,MHz catalogue using a region-based source extraction technique, the details of which are presented in Sect.~\ref{sec:masking} and Appendix~\ref{app:crossmatching}.

\subsubsection{GMRT 325\,MHz}
We use the 325\,MHz source catalogue presented in \citet{tisanic2019}; full details of the data reduction, imaging, source extraction and catalogue validation are provided in that paper. The COSMOS field was observed with the GMRT at 325\,MHz in a single pointing (project 07SCB01; PI: S.~Croft), with a total bandwidth of 32\,MHz and observations lasting 45\,h, covering the $\sim$2\,deg$^2$ COSMOS field. The data were reduced with the \textsc{SPAM} pipeline (Source Peeling and Atmospheric Modelling; \citealt{Intema2017}), producing a final image with a synthesised beam of $10.8^{\prime\prime} \times 9.5^{\prime\prime}$ and a median rms noise of 97\,$\mu$Jy\,beam$^{-1}$. Sources were extracted using \textsc{BLOBCAT} \citep{Hales2012} at $5\sigma$, yielding a catalogue of 633 sources, 177 of which are classified as extended based on the total-to-peak flux density ratio.

\subsubsection{GMRT 610\,MHz}
As with 325\,MHz, we adopt the 610\,MHz catalogue of \citet{tisanic2019}. The COSMOS field at 610\,MHz (central frequency 608\,MHz) was observed through a 19-pointing GMRT mosaic (project 11HRK01; PI: H.~R.~Kl\"{o}ckner), covering the full $\sim$2\,deg$^2$ COSMOS area, with a total of 86\,h of observations and a bandwidth of 32\,MHz. The data were reduced with the \textsc{SPAM} pipeline. The final mosaic has a synthesised beam of $5.6^{\prime\prime} \times 3.9^{\prime\prime}$ and a median rms of 39\,$\mu$Jy\,beam$^{-1}$. Source extraction with \textsc{BLOBCAT} at $5\sigma$ yielded 999 sources, 196 of which are classified as extended.

\subsubsection{VLA-COSMOS 1.4\,GHz Joint Project}\label{sec:vla1}

We use the VLA--COSMOS 1.4\,GHz Joint Project catalogue \citep{Schinnerer2010}, as adopted by \citet{tisanic2019}. The catalogue combines the VLA--COSMOS 1.4\,GHz Large Project (full 2\,deg$^2$ field, $1.5^{\prime\prime}\times1.4^{\prime\prime}$, rms 10--15\,$\mu$Jy\,beam$^{-1}$; \citealt{Schinnerer2007}) with the Deep Project (central $50^{\prime}\times50^{\prime}$, $2.5^{\prime\prime}\times2.5^{\prime\prime}$, rms 12\,$\mu$Jy\,beam$^{-1}$; \citealt{Schinnerer2010}). The resulting joint catalogue has an average rms sensitivity of $\sim12\,\mu$Jy\,beam$^{-1}$ and contains 2865 radio sources.

The Large Project consisted of $240\,\mathrm{h}$ of observations over 23 pointings across the COSMOS field, while the Deep Project supplemented the seven central pointings with an additional $58\,\mathrm{h}$ of A-configuration observations. Source extraction for the joint catalogue used \textsc{SExtractor} \citep{Bertin1996} and the AIPS task \textsc{SAD} (Search And Destroy), as described in \citet{Schinnerer2010}. Extended sources were identified from the integrated-to-peak flux density ratio and verified visually.

\subsubsection{VLA-COSMOS 3\,GHz Large Project} \label{sec:vla3}

The VLA-COSMOS 3\,GHz Large Project \citep{Smolcic2017b} is among the most sensitive wide-area radio surveys of the COSMOS field, imaging 2~deg$^2$ with 384\,h on the Karl G. Jansky VLA. The data were obtained in A and C configurations through 192 pointings with a total bandwidth of 2084\,MHz, split into 16 spectral windows of 128\,MHz each. The resulting mosaic image achieves a median rms of 2.3\,$\mu$Jy\,beam$^{-1}$ and provides an angular resolution of $0.75^{\prime\prime}$, allowing precise source localisation and deblending of compact and extended structures.

Each pointing was imaged separately using the multi-scale, multi-frequency synthesis algorithm (MSMF; \citealt{RauCornwell2011}), which had been demonstrated to provide optimal rms performance and reduced sidelobe contamination \citep{Novak2015}. The observations were calibrated using the NRAO VLA pipeline and imaged with \textsc{CASA}. The main source catalogue contains 10\,830 radio sources detected at $\geq5\sigma$, extracted with \textsc{BLOBCAT}. For the purposes of multi-wavelength counterpart identification and scientific analysis, only the 1.77~deg$^2$ region is used, encompassing $\sim$8\,700 sources. A fraction of these ($\sim$1\,500) are flagged as extended, based on the ratio of integrated to peak flux and visual inspection.

\begin{figure}[!ht]
    \centering
    \includegraphics[width=\columnwidth]{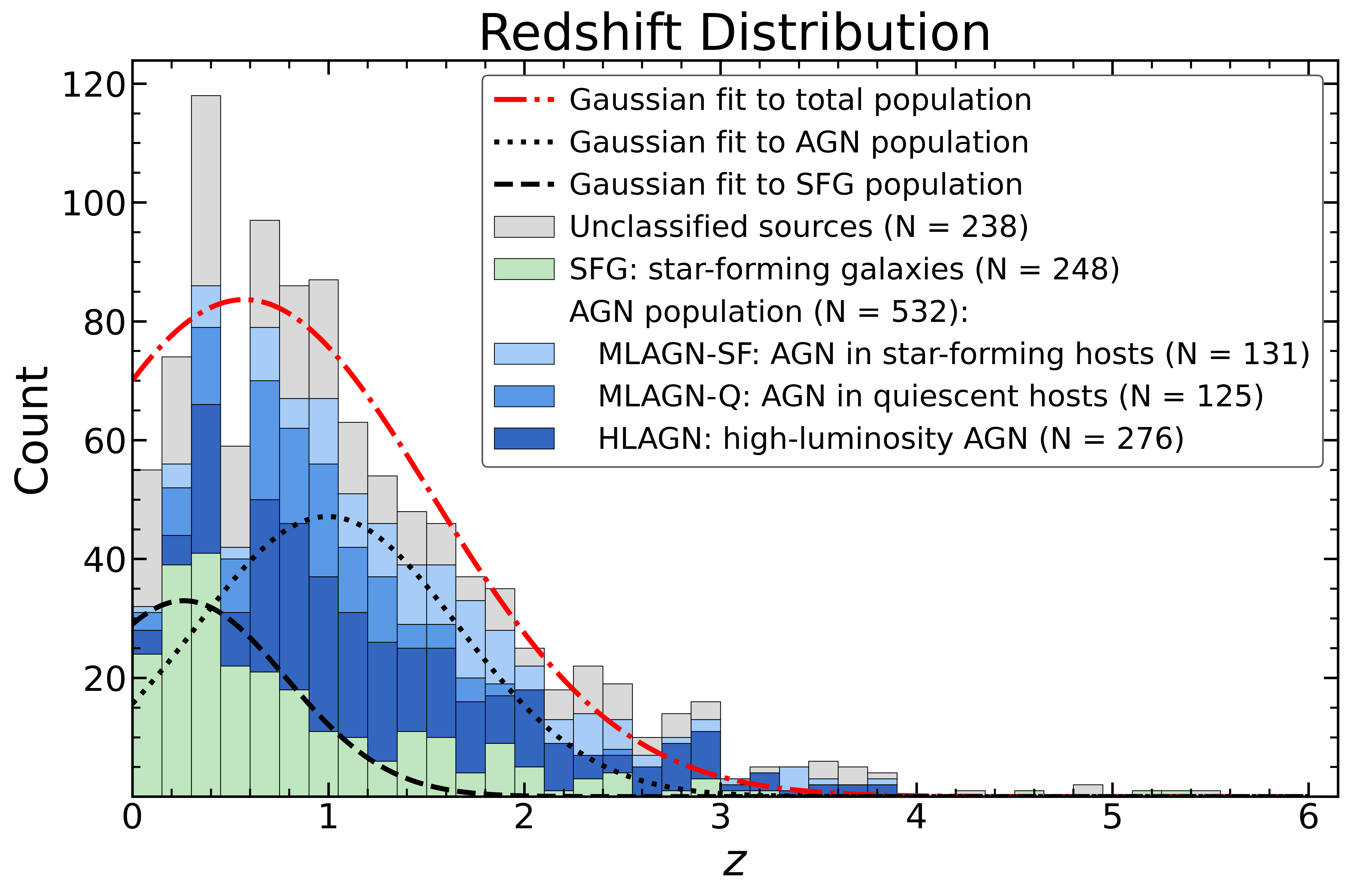}
    \caption{Redshift distribution of the radio sources in this study, decomposed into SFGs, AGN (three subgroups, as classified in the COSMOSVLA3 \citep{Smolcic2017a} counterparts catalogue) and unclassified sources (see legend). The AGN population is decomposed into moderate-to-high radiative-luminosity AGN (HLAGN), and low-to-moderate radiative-luminosity AGN (MLAGN) in quiescent hosts (MLAGN-Q) and in star-forming hosts (MLAGN-SF). Gaussian fits to the total, AGN (combined HLAGN, MLAGN-Q and MLAGN-SF) and SFG populations are also shown (see legend for line styles).}
    \label{fig:redshift_distribution}
\end{figure}

\subsection{Catalogue construction from the LOFAR mosaic}\label{sec:masking}

\subsubsection{Source extraction from LOFAR mosaic}\label{sec:source_extraction}

In the COSMOS field, the high density of faint, extended and blended radio sources makes a purely component-based extraction approach less suitable for the LOFAR 144\,MHz image (see Fig.~\ref{fig:lofar144_map}). Although standard tools such as \textsc{BLOBCAT} and \textsc{PyBDSF} \citep{Mohan2015} are well suited for automated source/component catalogues, our aim was to define contiguous emission regions that include the full extended or blended emission. In this work, \textsc{PyBDSF} is used as a complementary component-based extraction on the 144\,MHz mosaic, for cross-matching and comparison with our mask-based regions. Details on the PyBDSF catalogue are presented in the data paper (Vardoulaki et al. in prep.). This is particularly important given the relatively large and elongated LOFAR beam ($15^{\prime\prime}\times6^{\prime\prime}$).

We therefore developed and employed a custom threshold-based detection technique to construct a region-based LOFAR mask catalogue. The resulting LOFAR masks were cross-matched with the VLA catalogues, a PyBDSF catalogue generated from the 144\,MHz mosaic through a two-pass source-extraction procedure and the COSMOS Super-deblended catalogue, created with the methodology explained in \citep{Shuowen2018,Liu2018}, to identify the central counterpart and correct for secondary blended contributions. A $4.5\sigma$ detection threshold, corresponding to 450\,$\mu$Jy\,beam$^{-1}$ for a global rms of $\sigma=100\,\mu$Jy\,beam$^{-1}$, was adopted following the reliability assessment presented in Appendix~\ref{app:catalogreliability}, yielding 2462 initial LOFAR emission regions.

\subsubsection{Flux correction methodology for blended sources}

At 144\,MHz, the relatively low angular resolution of the LOFAR observations makes blending far more widespread than at higher frequencies, necessitating a dedicated flux correction procedure. To ensure that the measured flux densities reflect the emission associated with the main radio source, we implemented a systematic approach based on spatial masking and catalogue cross-matching. We represent each LOFAR-detected region by a binary mask and match sources from the external catalogues against the mask footprint to identify the central source, secondary components, and the multi-wavelength information required for the radio SED construction.

The identification of the central radio source within each mask follows a hierarchical positional approach. When a known Fanaroff–Riley (FR) source is present—based on the catalogue of \citet{Vardoulaki2021a}, which extends the VLA 3\,GHz Counterpart catalogue of \citet{Smolcic2017a}—its RA and Dec coordinates are adopted as the reference position. If no FR object is present, the position of a matched VLA 3\,GHz Counterpart source is used when available. Otherwise, the LOFAR peak-flux pixel position is adopted.

Once the central source is identified, we correct the measured LOFAR flux density for possible contamination from additional components located within the same mask. We obtain the mask-integrated LOFAR flux by summing the pixel values within the mask and converting from Jy\,beam$^{-1}$ to Jy. In practice, we examine all other Super-deblended sources found inside the mask and subtract their catalogued 144\,MHz flux densities, derived through Gaussian fitting on the LOFAR mosaic, from the total LOFAR flux, preserving only the emission associated with the central source. A systematic flux calibration uncertainty of 15\% is adopted for all 144\,MHz flux density measurements, following the LoTSS-DR2 flux-scale uncertainty reported by \citet{Shimwell2022}. The full description of this flux-correction procedure, including the treatment of artefact-dominated masks, is presented in Appendix~\ref{app:fluxcorr}.

Two Giant Radio Galaxies (GRGs) identified in the COSMOS field by \citet{Delhaize2020} required dedicated handling, because their extended lobe emission is fragmented into multiple detection islands under the binary-mask scheme. Their treatment, described in Appendix~\ref{app:grgtreatment}, merges the associated lobe emission into the corresponding core components and removes the non-core mask entries, reducing the initial 2462 LOFAR mask regions to 2446 catalogue entries.

In this mask catalogue, 1451 of the 2446 LOFAR islands (59.3\%) have at least one ancillary mask-level match. Reference coordinates are assigned hierarchically: FR positions are adopted for 106 islands, non-FR Counterpart positions for 762 islands and the LOFAR peak-flux pixel for the remaining 1578 islands. This hierarchy is used for the Super-deblended matching, where 1084 islands have a match, of which 850 are matched relative to an FR/Counterpart-based reference position and 234 relative to the LOFAR peak-flux pixel. Multiple Super-deblended candidates are found for 593 of these 1084 islands (54.7\%), requiring nearest-neighbour selection with respect to the adopted reference coordinate. PyBDSF matches are found for 1233 islands at the mask level, of which 886 are associated with sources retained in the final matched sample.

\subsubsection{144\,MHz value-added region-based catalogue}
\label{subsec:final_lofar_catalog}

The 144\,MHz value-added region-based catalogue is summarised in Table~\ref{tab:lofar_catalog}. Of the 2446 GRG-corrected mask regions, 1085 are retained in the final cross-matched sample as sources with a confirmed counterpart in the VLA 3\,GHz or Super-deblended catalogue. The right panel of Fig.~\ref{fig:lofar144_map} illustrates the mask-level selection, distinguishing the regions retained in the value-added catalogue from those excluded after cross-matching. The table reports the main catalogue properties, including flux density measurements at 144\,MHz (LOFAR), 325 and 610\,MHz (GMRT), and 1.4 and 3\,GHz (VLA), together with redshifts and population classifications. For sources with counterparts in the \citet{Smolcic2017a} catalogue, we adopt the corresponding RxAGN or clean SFG classification, including the subdivision of AGN into HLAGN, MLAGN-Q (quiescent hosts), and MLAGN-SF (star-forming hosts); we refer the reader to that publication for further details. Fig.~\ref{fig:redshift_distribution} presents the redshift distribution of the radio sources, illustrating the relative contributions of SFGs, AGN and sources without an available classification.

\begin{table}[!ht]
\centering
\caption{Summary statistics and numbers of the 144\,MHz value-added region-based catalogue.
}
\label{tab:lofar_catalog}
\begin{tabular}{p{0.59\columnwidth} p{0.23\columnwidth}}
\hline
\textbf{Quantity} & \textbf{Value} \\
\hline
Survey field & COSMOS \\
Survey area & $\sim$2 deg$^{2}$ \\
\hline
Total 144\,MHz region-based sources & 2462 \\
Total GRG-corrected 144\,MHz region-based sources & 2446 \\
Sources in the final cross-matched sample & 1085 \\
\hline
AGN sources ($N_{\mathrm{AGN}}$) & 534 (49.2\%) \\
SFG sources ($N_{\mathrm{SFG}}$) & 248 (22.9\%) \\
Unclassified sources ($N_{\mathrm{unc}}$) & 303 (27.9\%) \\
Resolved / unresolved sources & 462 / 623 \\
\hline
Sources with available redshift ($N_{z}$) & 1018 \\
Redshift completeness ($N_{z}/N_{\mathrm{tot}}$) & 0.938 (93.8\%) \\
Mean redshift ($\langle z \rangle$) & 1.138 \\
Median redshift ($z_{\mathrm{med}}$) & 0.934 \\
Redshift range ($z_{\min}$--$z_{\max}$) & 0.010--5.469 \\
\hline
\end{tabular}
\end{table}

\subsection{Sample definition}\label{sec:sample}

\subsubsection{Radio-excess AGN (RxAGN)}

To construct a subsample of AGN with flux-density measurements across the available radio bands, we followed a multi-step cross-matching approach inspired by \citet{tisanic2020}. Starting from the VLA-COSMOS 1.4\,GHz and 3\,GHz catalogues, we initially matched sources using the common VLA source identifier provided in both catalogues, yielding 2335 sources detected at both VLA frequencies. These were then cross-matched with the GMRT 610 and 325\,MHz catalogues in sequence. The LOFAR 144\,MHz measurements were incorporated using the VLA identifier stored during the construction of the region-based catalogue (Sect.~\ref{sec:masking}). This procedure produced a multi-frequency catalogue spanning 144\,MHz to 3\,GHz.

From this multi-frequency catalogue we selected RxAGN, defined as sources whose rest-frame 1.4\,GHz luminosity exceeds that expected from star formation. Following the empirical criterion of \citet{Delvecchio2017}, we classified a source as radio-excess when $\log_{10}(L_{1.4\,\mathrm{GHz}}/\mathrm{SFR}_{\mathrm{TIR}})>21.984(1+z)^{0.013}$, where $L_{1.4\,\mathrm{GHz}}$ is the rest-frame radio luminosity and $\mathrm{SFR}_{\mathrm{TIR}}$ is the star-formation rate inferred from the infrared luminosity. This threshold corresponds to a redshift-dependent 3$\sigma$ excess above the radio emission expected from star formation. This selection yielded 941 RxAGN.

In parallel, we further restricted the sample to $0 \leq z \leq 4$ and $24 \le \log_{10}(L_{1.4\,\mathrm{GHz}}/\mathrm{W\,Hz}^{-1}) \le 26$, motivated by the RxAGN completeness in COSMOS 3\,GHz data (mean $\sim$100\% up to $z\sim1$, above $\sim$75\% out to $z=4$). These criteria yield 939 sources and their intersection with the 941 RxAGN defines the final sample of 545 sources. The $N_{\rm AGN}=534$ sources listed in Table~\ref{tab:lofar_catalog} instead reflect the AGN classification of \citet{Smolcic2017a}. Throughout this work, non-detections at any radio frequency are treated as $5\sigma$ upper limits, where $\sigma$ is the global rms noise of the respective survey. The final RxAGN sample comprises 262 sources detected at 144\,MHz and 283 upper limits.

\begin{figure*}[ht]
    \centering
    \includegraphics[width=0.75\textwidth]{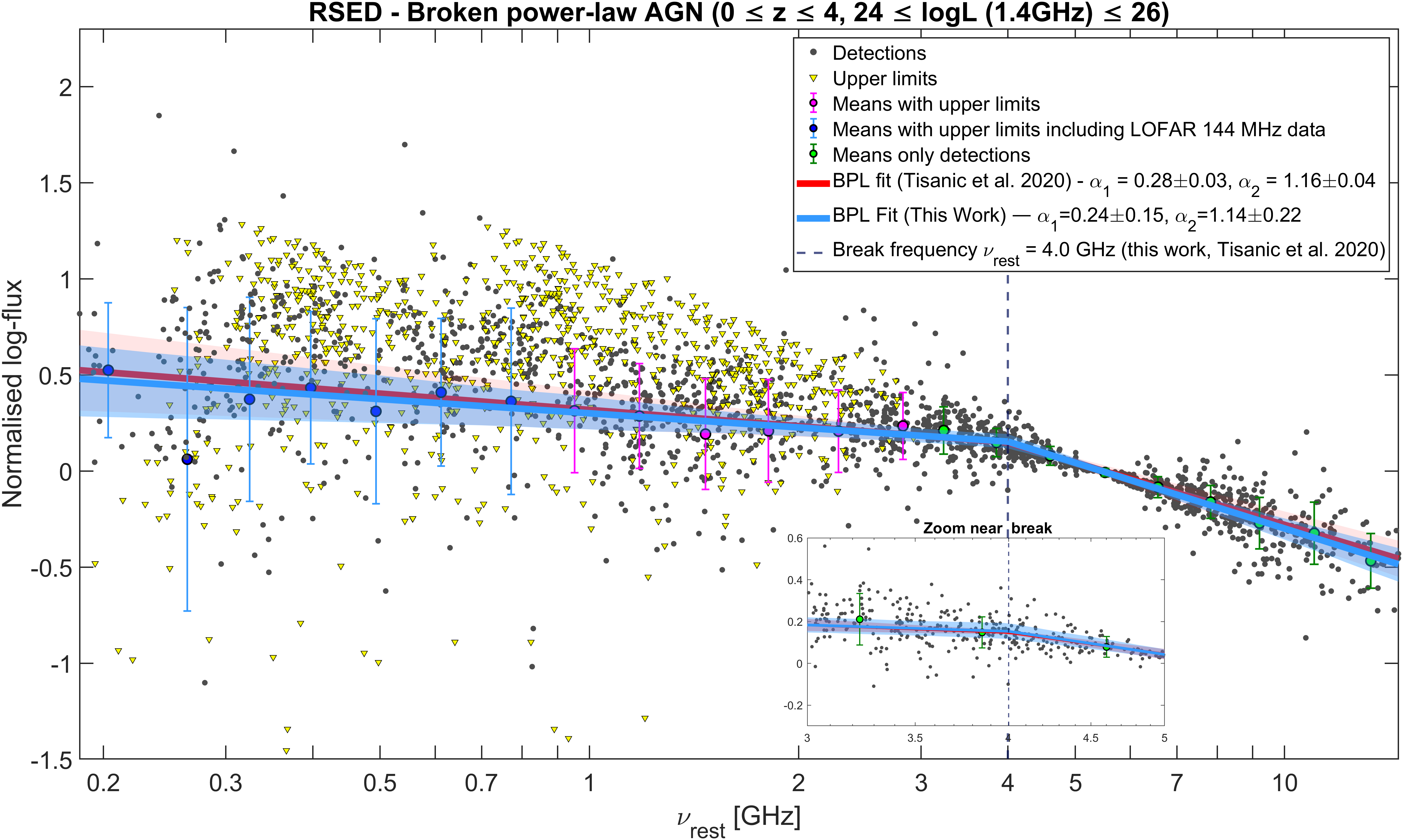}
    \caption{Average radio SED of RxAGN in the frequency range 144\,MHz to 3\,GHz. Normalised log-flux densities are shown as a function of rest-frame frequency. Grey points show individual detections, while downward yellow triangles denote upper limits. Magenta means indicate binned mean values computed using both detections and upper limits, while green means represent bins containing only detections. The blue curve shows the updated BPL fit obtained with the extended dataset including 144\,MHz data, fixed at the identified break frequency of 4.0\,GHz, with its 1$\sigma$ confidence interval.}
    \label{fig:rxagn_rsed}
\end{figure*}

\subsubsection{High-SFR SFGs (HSFGs)}

In parallel with the AGN sample, we constructed a subsample of HSFGs whose radio emission is driven by SF processes, following the definition of \citet{tisanic2019}. Starting from the clean star-forming galaxy sample (CSFG) of \citet{Smolcic2017a}, sources with a $>3\sigma$ radio excess relative to that expected from their infrared-derived SFR were excluded. SFRs were computed from the 8--1000\,$\mu$m rest-frame infrared luminosity using the best-fit galaxy template, converted to SFR via the \citet{Kennicutt1998} conversion factor and scaled to a \citet{Chabrier2003} initial mass function (IMF) \citep{Delvecchio2017}. A conservative lower limit of ${\rm SFR} \geq 100\,M_\odot\,{\rm yr}^{-1}$ is imposed over the redshift range $0.3 \leq z \leq 4$, as this cut minimises incompleteness above $z \approx 2$ (Fig.~1 of \citealt{tisanic2019}), who verified this by repeating their SED analysis on the more complete $z\lesssim2$ subsample and finding no significant difference, yielding a final sample of 306 HSFGs.

Of the 306 HSFGs, 49 are detected in our 144\,MHz value-added catalogue. These detections were matched to the HSFG sample of \citet{tisanic2019} via RA/Dec and visually verified against the LOFAR 144\,MHz mosaic. To preserve the statistical completeness of the sample, we additionally incorporated the remaining 257 HSFGs as non-detections, with $5\sigma$ upper limits assigned as in the AGN sample.

\section{Analysis and Results}
\label{sec:analysis}

\subsection{Rest-frame radio SED construction and flux normalisation}
\label{sec:normalisation}

To construct average radio SEDs, flux densities are placed on a common rest-frame frequency scale using each source's redshift, $\nu_{\mathrm{rest}} = \nu_{\mathrm{obs}} (1+z)$, allowing consistent comparison in the rest frame. The flux densities are then grouped according to their rest-frame frequencies into logarithmic frequency bins, whose mean values are used for model fitting.

The redshifts used in this work for both populations are drawn from the catalogue of \citet{Smolcic2017a}, which provides the best available redshift for each source. These are either spectroscopic ($\sim$34\%), compiled from surveys such as zCOSMOS, VUDS, MOSDEF and SDSS~DR12, or photometric ($\sim$64\%) from the COSMOS2015 catalogue \citep{Laigle2016}, derived by SED fitting with \textsc{LePhare} \citep{LePHARE2011}. The photometric redshift accuracy is $\sigma_{\Delta z/(1+z)} = 0.01$, verified against the spectroscopic sample \citep{Smolcic2017a}.

\begin{figure*}[ht]
\centering
\begin{subfigure}{0.49\textwidth}
    \centering
    \includegraphics[width=\textwidth]{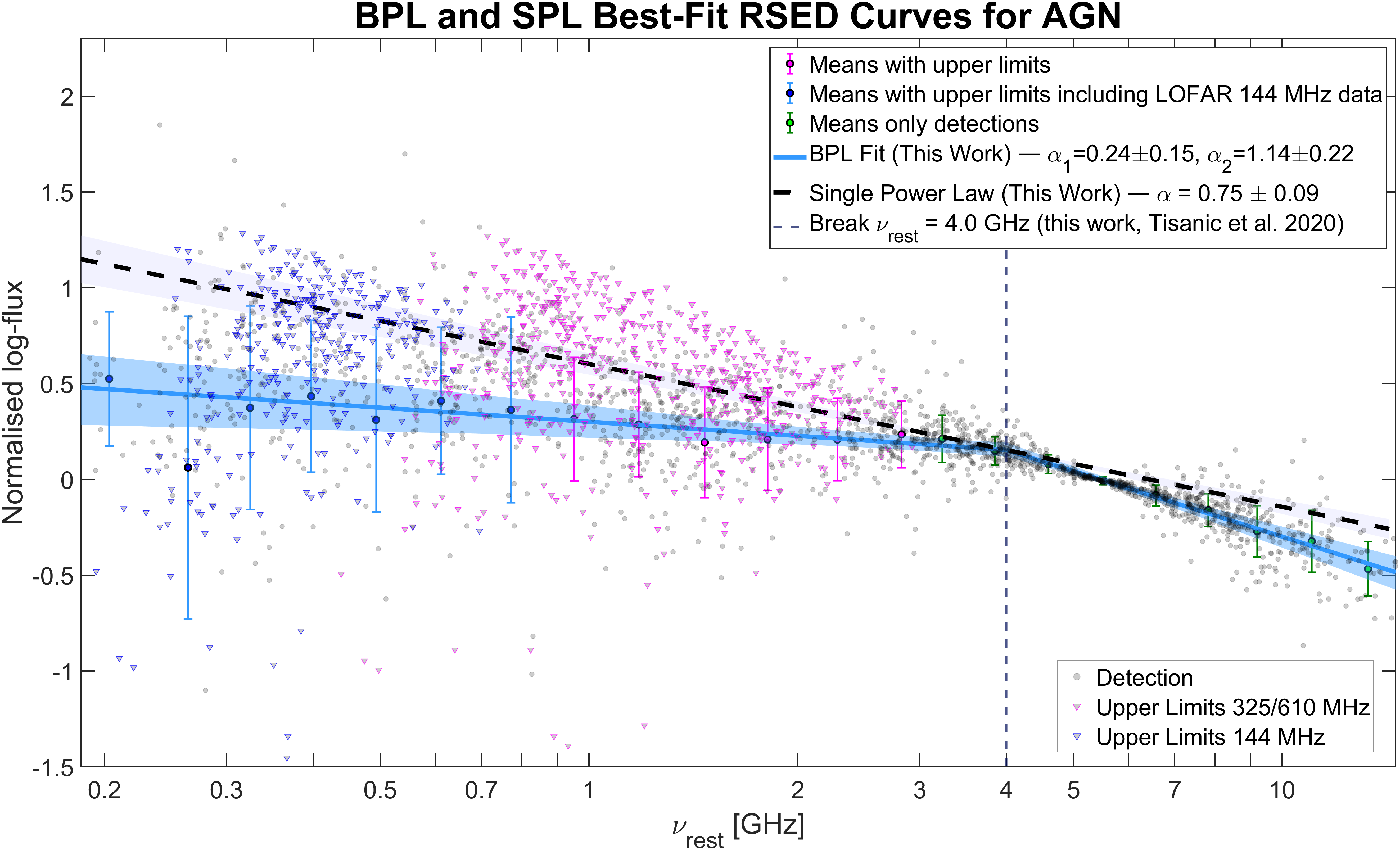}
\end{subfigure}
\hfill
\begin{subfigure}{0.49\textwidth}
    \centering
    \includegraphics[width=\textwidth]{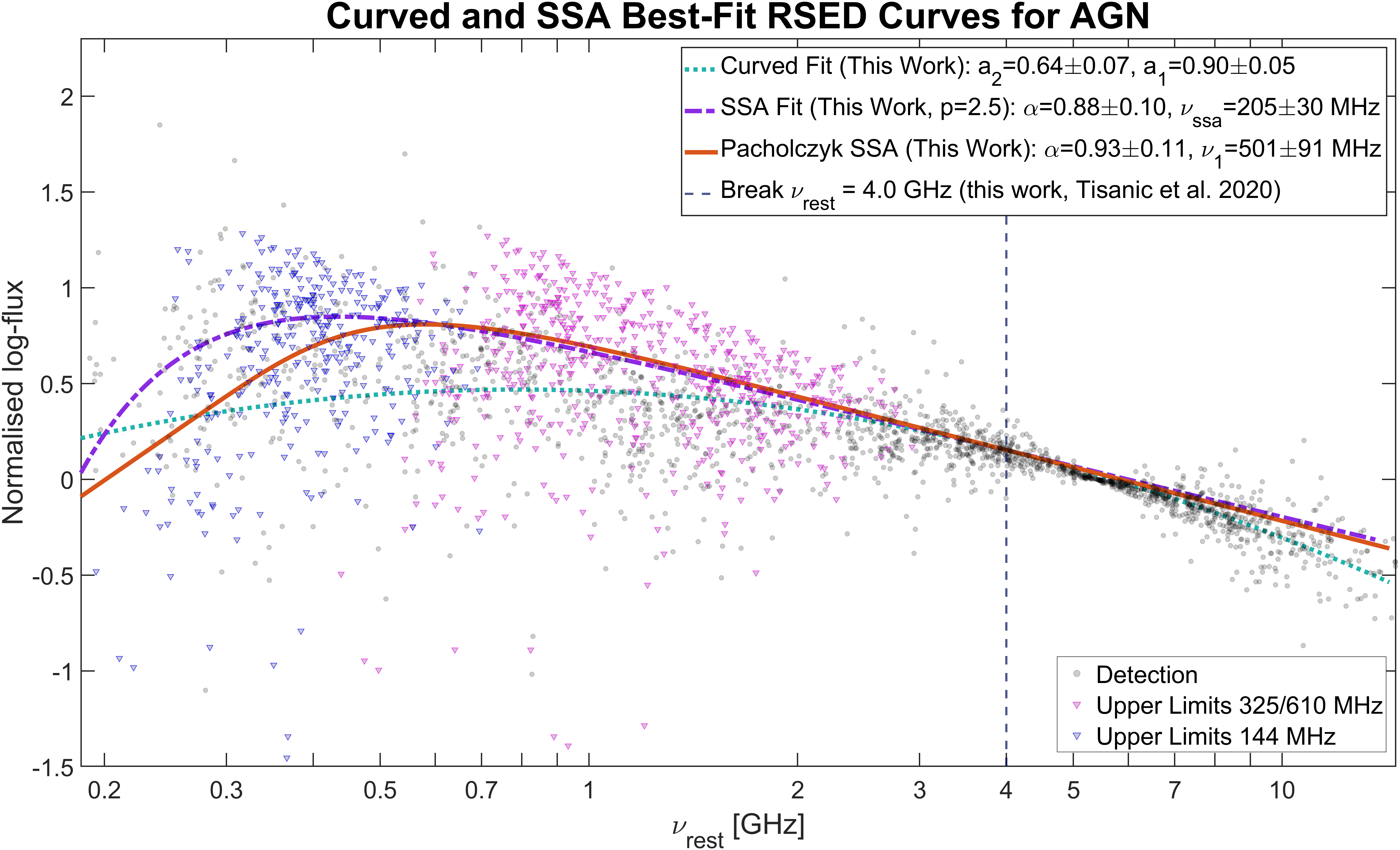}
\end{subfigure}
\caption{Comparison of best-fit radio SED curves for RxAGN. The left panel shows BPL and SPL best-fit models, while the right panel shows curved and synchrotron self-absorption (SSA) best-fit models (both derived in this work). Grey points show individual detections. In the left panel, magenta means indicate binned mean values computed using both detections and upper limits, blue means correspond to 144\,MHz-based bins including upper limits and green means represent bins containing only detections, with vertical error bars indicating the standard error on the mean; the blue line shows the BPL fit and the black dashed line shows the single power-law fit, and the shaded blue area shows the $1\sigma$ MCMC posterior confidence region of the updated BPL fit. In the right panel, the olive dotted line shows the curved fit, the purple dash-dotted line shows the SSA fit and the orange solid line shows the \citet{Pacholczyk1977} SSA fit, overlaid on the same individual detections shown in the left panel. The dark blue dashed vertical line marks the adopted rest-frame break frequency at 4.0~GHz, from the grid-search analysis in this work.}
\label{fig:agn_models}
\end{figure*}

\begin{figure*}[ht]
    \centering
    \includegraphics[width=0.75\textwidth]{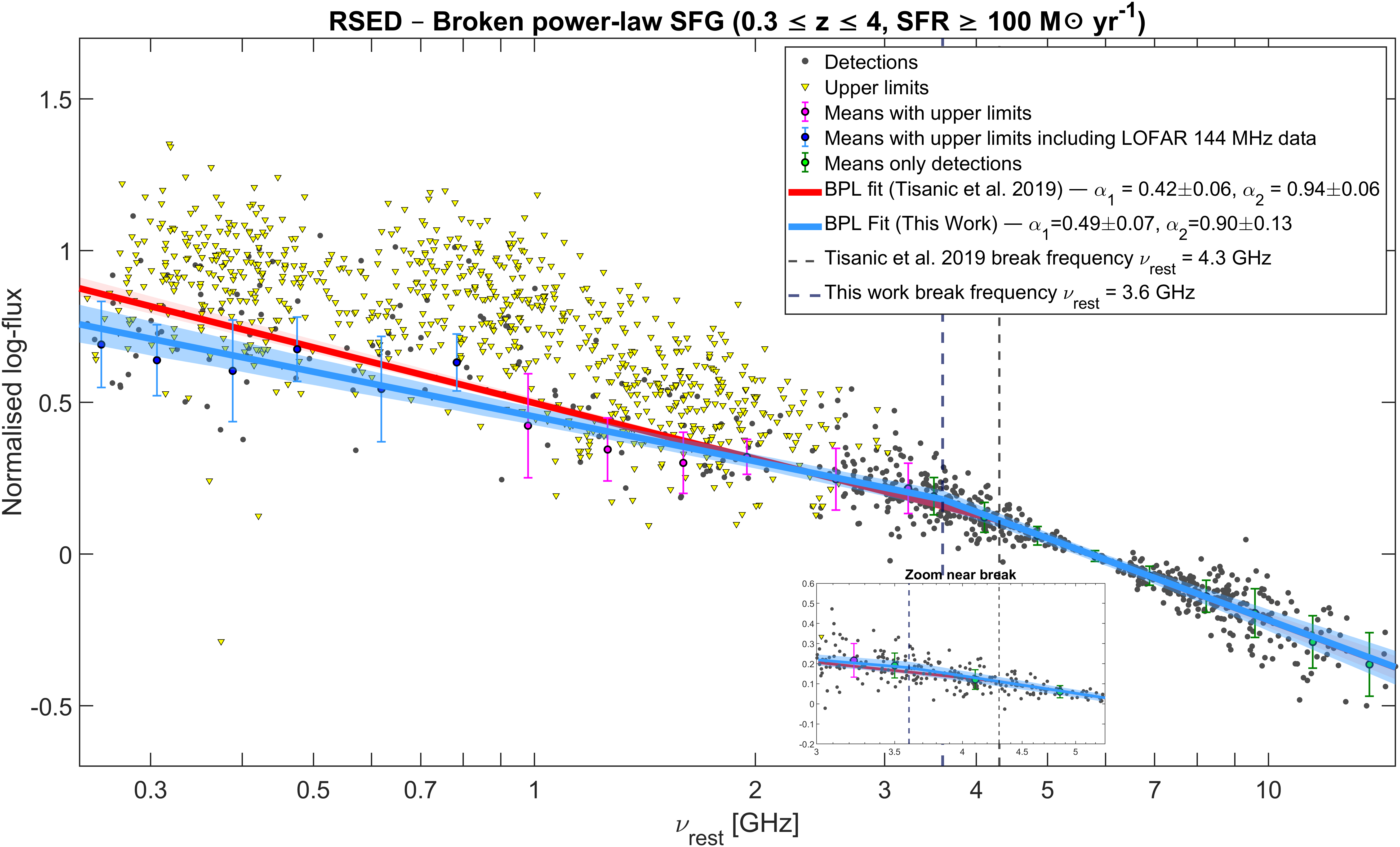}
    \caption{Same as Fig.~\ref{fig:rxagn_rsed} but for HSFGs. The red line and shaded region show the BPL model of \citet{tisanic2019}, with its break fixed at 4.3\,GHz (black dashed line); the dark blue dashed line marks the identified break at 3.6\,GHz from the grid-search analysis; the blue curve shows the updated BPL fit, with its 1$\sigma$ confidence interval.}
    \label{fig:hsfg_rsed}
\end{figure*}

\begin{figure*}[ht]
\centering
\begin{subfigure}{0.49\textwidth}
    \centering
    \includegraphics[width=\textwidth]{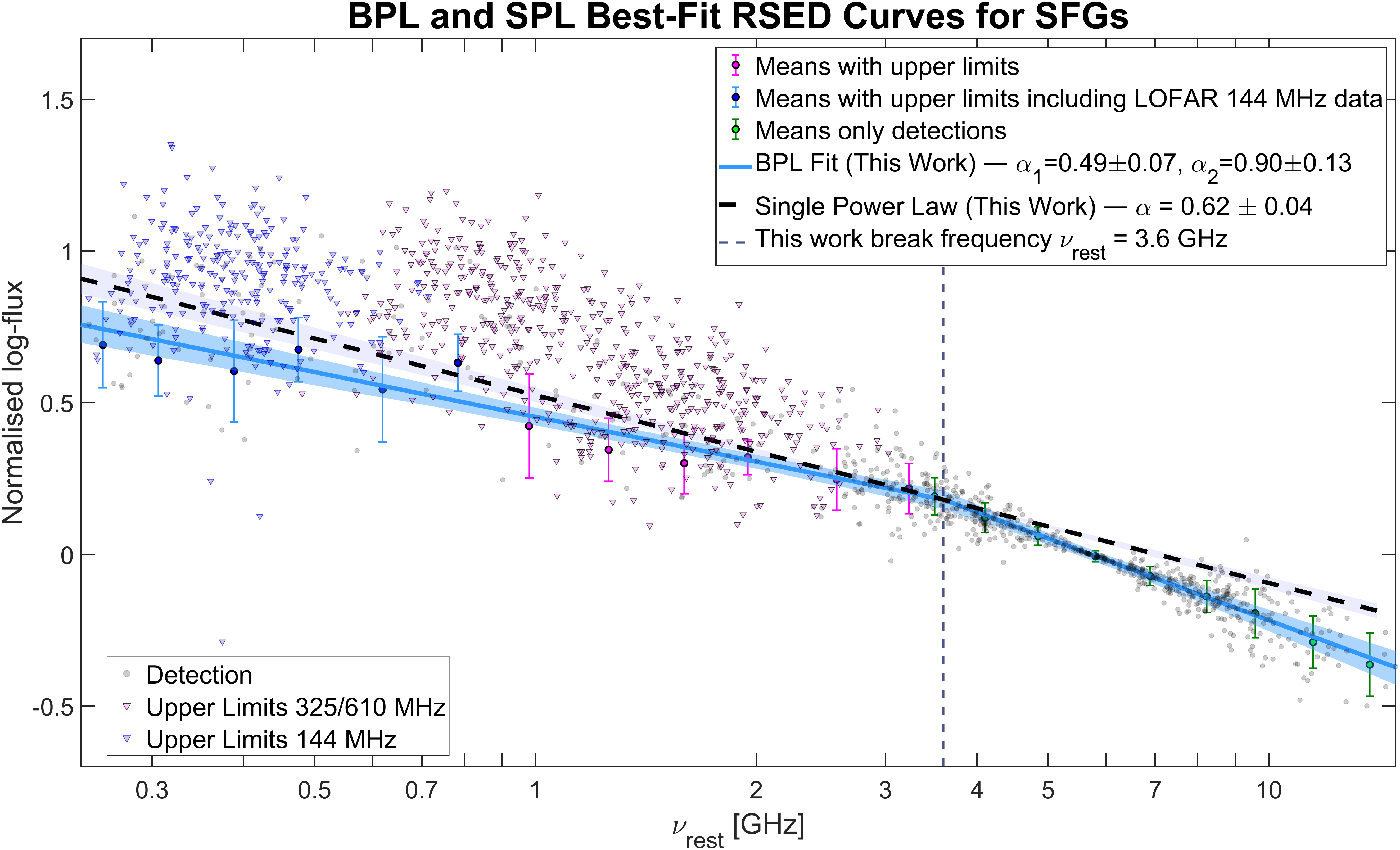}
\end{subfigure}
\hfill
\begin{subfigure}{0.49\textwidth}
    \centering
    \includegraphics[width=\textwidth]{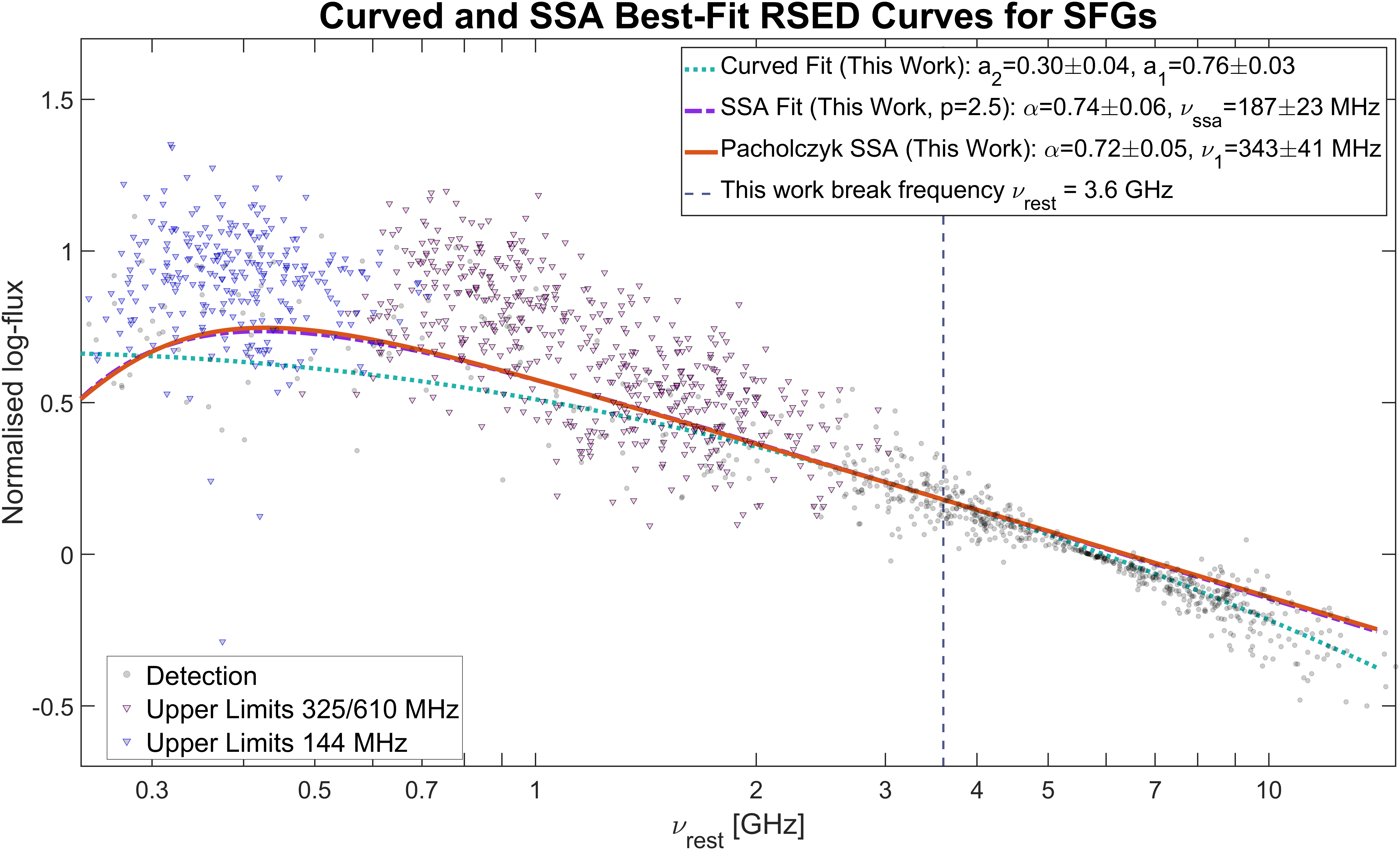}
\end{subfigure}
\caption{Same as Fig.~\ref{fig:agn_models} but for SFGs. The dashed vertical line marks the optimal break frequency at 3.6~GHz determined in this work.}
\label{fig:sfg_models}
\end{figure*}

Following \citet{tisanic2019, tisanic2020}, we normalise the flux densities of detections and upper limits at a fixed rest-frame frequency for each population, ensuring that the average is not weighted toward the brightest objects. For each source, a power law fitted in log space between the 1.4 and 3\,GHz flux densities is evaluated at the normalisation frequency $\nu_{\rm norm}$ and used to divide all flux densities and upper limits before constructing the average SED. We define $\nu_{\rm norm}$ as the population mean of the geometric-mean rest-frame frequency per-source $\sqrt{\nu_{\rm rest,1.4}\nu_{\rm rest,3}}$, generating $\nu_{\rm norm}=5.4$ and $5.7$\,GHz for RxAGN and HSFGs, respectively (the latter consistent with \citealt{tisanic2019}). The difference between the two normalisation frequencies primarily reflects the different redshift distributions of the populations and assumes that the resulting rest-frame sampling provides a representative average SED after normalisation.

\subsection{RxAGN Radio SED Results}\label{sec:rxagn_results}

Building on \citet{tisanic2020}, our RxAGN analysis follows and extends their methodology, applied to the sample defined in Sect.~\ref{sec:sample}. For the construction of the radio SEDs of RxAGN, we incorporated flux density measurements at 3\,GHz, 1.4\,GHz, 610\,MHz and 325\,MHz, along with newly included 144\,MHz data from LOFAR. We incorporated upper limits as left-censored measurements and converted them to right-censored form by negating the log-flux values, following \citet{Feigelson1985}. We applied a Kaplan–Meier estimator \citep{KaplanMeier} within each frequency bin to derive the non-parametric survival function of the negated log-flux distribution. We then fitted a Weibull distribution \citep{Lai2006} to this survival function to obtain the mean normalised log-flux density per bin, which was subsequently used for the BPL fit.

\citet{tisanic2020} treated the break frequency as a free parameter using Markov Chain Monte Carlo (MCMC) fitting combined with Orthogonal Distance Regression (ODR), obtaining $\nu_{\rm b}=4.0\pm0.2$\,GHz with $\alpha_1 = 0.28$ below the break and $\alpha_2 = 1.16$ above it (their Fig.~3). To ensure methodological consistency and independently re-estimate the break location with the expanded dataset, we performed a grid search over candidate break frequencies spanning 0.1 to 10\,GHz (the search range is chosen to fully encompass the frequency range spanned by our multi-band dataset), low enough to capture the sub-GHz breaks reported in individual, well-resolved radio galaxies \citep{Harwood2017}. The combined posterior uncertainty, $\sigma(\alpha_1)+\sigma(\alpha_2)$, reaches its minimum at $\nu_{\rm b}=4.0$\,GHz, consistent with a grid-search consistency range of $\nu_{\rm b}=4.0^{+0.5}_{-0.5}$\,GHz (see Appendix~\ref{app:breakselection}, Fig.~\ref{fig:break_selection}). We further verify that the $x$-axis uncertainties from redshift errors are small relative to the adopted frequency bin widths and do not significantly affect the fitted parameters, so we adopt a $y$-only MCMC implementation using only the binned mean flux-density uncertainties.

Using the expanded dataset, we re-estimate both BPL slopes for the AGN sample via MCMC fitting, obtaining a best-fit model (blue curve in Fig.~\ref{fig:rxagn_rsed}) with slopes $\alpha_1 = 0.24 \pm 0.15$ below the fixed 4.0\,GHz break and $\alpha_2 = 1.14 \pm 0.22$ above it. The parametric models derived in this work are compared in Fig.~\ref{fig:agn_models}, comprising the updated BPL fit, an SPL fit ($\alpha = 0.75 \pm 0.09$), a curved (polynomial) fit used as a purely mathematical model and two SSA-based fits.

The curved model is implemented as a second-order polynomial in logarithmic frequency, defined relative to the break point $(\nu_{\mathrm{b}}, S_0)$, a functional form commonly adopted to describe curved synchrotron spectra (e.g. \citealt{Massaro2004, Massaro2006}):
\begin{equation}
 S_{\mathrm{curv}}(\nu)= a_2\left[\log_{10}\!\left(\frac{\nu}{\nu_{\mathrm{b}}}\right)\right]^2 + a_1\log_{10}\!\left(\frac{\nu}{\nu_{\mathrm{b}}}\right) + a_0,
 \label{eq:agn_curved_model}
\end{equation}
where $S_{\mathrm{curv}}(\nu)$ denotes the mean normalised flux density in logarithmic space and $\nu_{\mathrm{b}}= 4.0~\mathrm{GHz}$.

The SSA-based model is formed as a power-law plus a low-frequency turnover term, motivated by synchrotron self-absorption in compact radio sources (e.g. \citealt{Pacholczyk1970, RybickiLightman1979}) and constrained to pass through $(\nu_{\mathrm{b}}, S_0)$:
\begin{equation}
S_{\mathrm{SSA}}(\nu)= A\,\log_{10}\!\left(\frac{\nu}{\nu_{\mathrm{b}}}\right)
-\left(\frac{\nu_{\mathrm{ssa}}}{\nu}\right)^{p}
+\left(\frac{\nu_{\mathrm{ssa}}}{\nu_{\mathrm{b}}}\right)^{p},
\label{eq:agn_ssa_model}
\end{equation}
where $A$ sets the logarithmic slope around the break frequency, while $\nu_{\mathrm{ssa}}$ and $p$ quantify the characteristic frequency and strength of the low-frequency turnover, respectively.

As a physically motivated alternative, we also fit the SSA model for a homogeneous synchrotron source described by \citet{Pacholczyk1977}, 
\begin{equation}
F_{\rm SSA, P}(\nu) \propto \nu^{5/2}\,\left[1 - \exp\!\left(
-\left(\frac{\nu}{\nu_{1}}\right)^{-\alpha - 5/2}\right)\right],
\label{eq:agn_pacholczyk_model}
\end{equation}
normalised to pass through $(\nu_{\rm b}, S_0)$, where $\alpha$ is the optically thin spectral index and $\nu_{1}$ is the self-absorption turnover frequency.

All three additional models were fitted to the same set of binned mean values as the BPL fit. The curved model produces effective spectral slopes of $\alpha_1 = 0.90 \pm 0.05$ and $\alpha_2 = 0.64 \pm 0.07$ evaluated below and above the break frequency respectively, while the SSA fit exhibits a low-frequency slope of $\alpha_1 = 0.88 \pm 0.10$ and a turnover frequency at $\nu_{\mathrm{ssa}} = 205 \pm 30~\mathrm{MHz}$. The \citet{Pacholczyk1977} SSA model yields $\alpha = 0.93 \pm 0.11$ and a turnover at $\nu_1 = 501 \pm 91~\mathrm{MHz}$.

\subsection{HSFGs Radio SED Results}\label{sec:hsfg_results} 

The analysis of the HSFG radio SEDs follows the normalisation procedure in Sect.~\ref{sec:normalisation}, incorporating flux densities at 3\,GHz, 1.4\,GHz, 610\,MHz and 325\,MHz, together with the newly included 144\,MHz LOFAR data. Consistent with \citet{tisanic2019}, we treat the break frequency as a free parameter during BPL fitting and incorporate survival analysis to account for non-detections. This fitting converged on a break at $\nu_{\rm b} = 4.3 \pm 0.6$\,GHz, with spectral indices $\alpha_1 = 0.42 \pm 0.06$ below the break and $\alpha_2 = 0.94 \pm 0.06$ above it, defining the reference BPL model used for comparison with our results. Upper limits were not fitted as detections but were included as censored data following the same Kaplan--Meier survival analysis described for the RxAGN subsample (Sect.~\ref{sec:rxagn_results}).

Including the LOFAR 144\,MHz detections and upper limits, we re-constrain both $\alpha_1$ below the break $(\nu < \nu_{\rm b})$ and $\alpha_2$ above it $(\nu > \nu_{\rm b})$, first updating the binned mean normalised flux densities through survival analysis and then refitting the BPL model to them. A grid-search analysis over candidate break frequencies spanning 0.1 to 10\,GHz, minimising the combined posterior uncertainty $\sigma(\alpha_1)+\sigma(\alpha_2)$, identifies $\nu_{\rm b} = 3.6^{+1.1}_{-0.6}$\,GHz as the optimal break frequency for the HSFGs population (grid-search consistency range; see Appendix~\ref{app:breakselection}, Fig.~\ref{fig:break_selection}). As for the RxAGN subsample, redshift uncertainties are smaller than the adopted bin widths and we therefore adopt a $y$-only MCMC implementation. The resulting parameters are $\alpha_1 = 0.49 \pm 0.07$ below the break and $\alpha_2 = 0.90 \pm 0.13$ above it, with the updated BPL fit shown as the blue curve in Fig.~\ref{fig:hsfg_rsed}.

A comparison of the parametric models derived in this work is shown in Fig.~\ref{fig:sfg_models}, comprising the updated BPL fit, an SPL fit ($\alpha = 0.62 \pm 0.04$), a curved fit and two SSA fits. All three additional models were fitted to the same binned mean values as the BPL fit, using the same functional forms as those adopted for the AGN radio SEDs (the corresponding fit relations are presented in Eqs.~\ref{eq:agn_curved_model}, \ref{eq:agn_ssa_model} and~\ref{eq:agn_pacholczyk_model}). The curved model produces effective spectral slopes of $\alpha_1 = 0.76 \pm 0.03$ and $\alpha_2 = 0.30 \pm 0.04$ evaluated below and above the break frequency respectively, while the SSA fit is defined by a low-frequency slope of $\alpha_{\rm SSA} = 0.74 \pm 0.06$ and a characteristic frequency $\nu_{\mathrm{ssa}} = 187 \pm 23~\mathrm{MHz}$. The \citet{Pacholczyk1977} SSA model yields $\alpha = 0.72 \pm 0.05$ and $\nu_1 = 343 \pm 41~\mathrm{MHz}$.

\subsection{Infrared--Radio Correlation}\label{sec:qtir_hsfg}

The IRRC was identified as a tight relation between thermal infrared and non-thermal radio emission in SFGs \citep{Helou1985, Condon1992, lisenfeld1996, Yun2001, Bell2003, Murphy2009, ivison2010, Sargent2010, Magnelli2015, CalistroRivera2017, Delhaize2017, Delvecchio2017, tisanic2019, Dezotti2024}. \citet{Murphy2009} highlights that deviations from the nominal IRRC can provide insight into the physical conditions of galaxies across cosmic time, making the redshift dependence of $q_{\mathrm{TIR}}$ a useful diagnostic of how the balance between infrared and radio emission in SFGs changes with redshift.

This relation is commonly interpreted in the calorimeter framework, where massive star formation produces dust-heated infrared and synchrotron radio emission from supernova-accelerated cosmic-ray electrons \citep{Voelk1989}. This framework is, however, a simplification: only in sufficiently dense, highly star-forming systems are cosmic-ray electrons and protons fully radiated away as synchrotron and secondary emission before they can escape or lose energy through non-radiative channels, whereas lower-density galaxies are better described as ``leaky-box'' systems in which calorimetry is incomplete \citep{HelouBicay1993, Lacki2010}. Our HSFG selection (SFR $\geq 100\,M_\odot\,{\rm yr}^{-1}$) lies close to the (U-)LIRG regime where the calorimeter approximation is expected to hold best (Sect.~\ref{sec:sfg_discussion}). Nonetheless, the finite cosmic-ray electron production timescale means the radio continuum does not trace star formation instantaneously (e.g. \citealt{ArangoToro2023, Cook2024}).

In the COSMOS field, radio AGN dominate the high-luminosity end of the radio population while SFGs dominate the faint regime \citep{Smolcic2009, Smolcic2017a, Smolcic2017b, Smolcic2017c, Ceraj2018, Vardoulaki2025}. Since the IRRC is driven by SF-related emission, radio AGN can introduce a radio-excess component that lowers $q_{\mathrm{TIR}}$ relative to the SF expectation, making AGN contamination key when interpreting its evolution.

The IRRC is commonly quantified through the parameter $q$, originally defined by \citet{Helou1985} as a ratio of far-infrared (FIR) to radio flux density, deliberately avoiding distance dependence. In this work, we adopt the total-infrared luminosity form $q_{\mathrm{TIR}}$, which quantifies the ratio of total infrared to radio luminosity and is equivalent to the flux-density definition when a consistent $K$-correction is applied. Since our sample spans a wide redshift range and $L_{\mathrm{TIR}}$ is derived from SED fitting, this luminosity-based form provides a consistent rest-frame measure of the infrared--radio ratio. Formally, $q_{\mathrm{TIR}}$ is defined as
\begin{equation}
q_{\mathrm{TIR}} =
\log_{10}\!\left(
\frac{L_{\mathrm{TIR}}}{3.75 \times 10^{12}\,\mathrm{W}}
\right)
-
\log_{10}\!\left(
\frac{L_{1.4\,\mathrm{GHz}}}{\mathrm{W\,Hz^{-1}}}
\right),
\end{equation}
where $L_{\mathrm{TIR}}$ denotes the total infrared luminosity integrated over $8$--$1000\,\mu$m from the best-fit SED template and $L_{1.4\,\mathrm{GHz}}$ the rest-frame 1.4\,GHz radio luminosity.

\begin{figure}[!htb]
    \centering
    \includegraphics[width=\columnwidth]{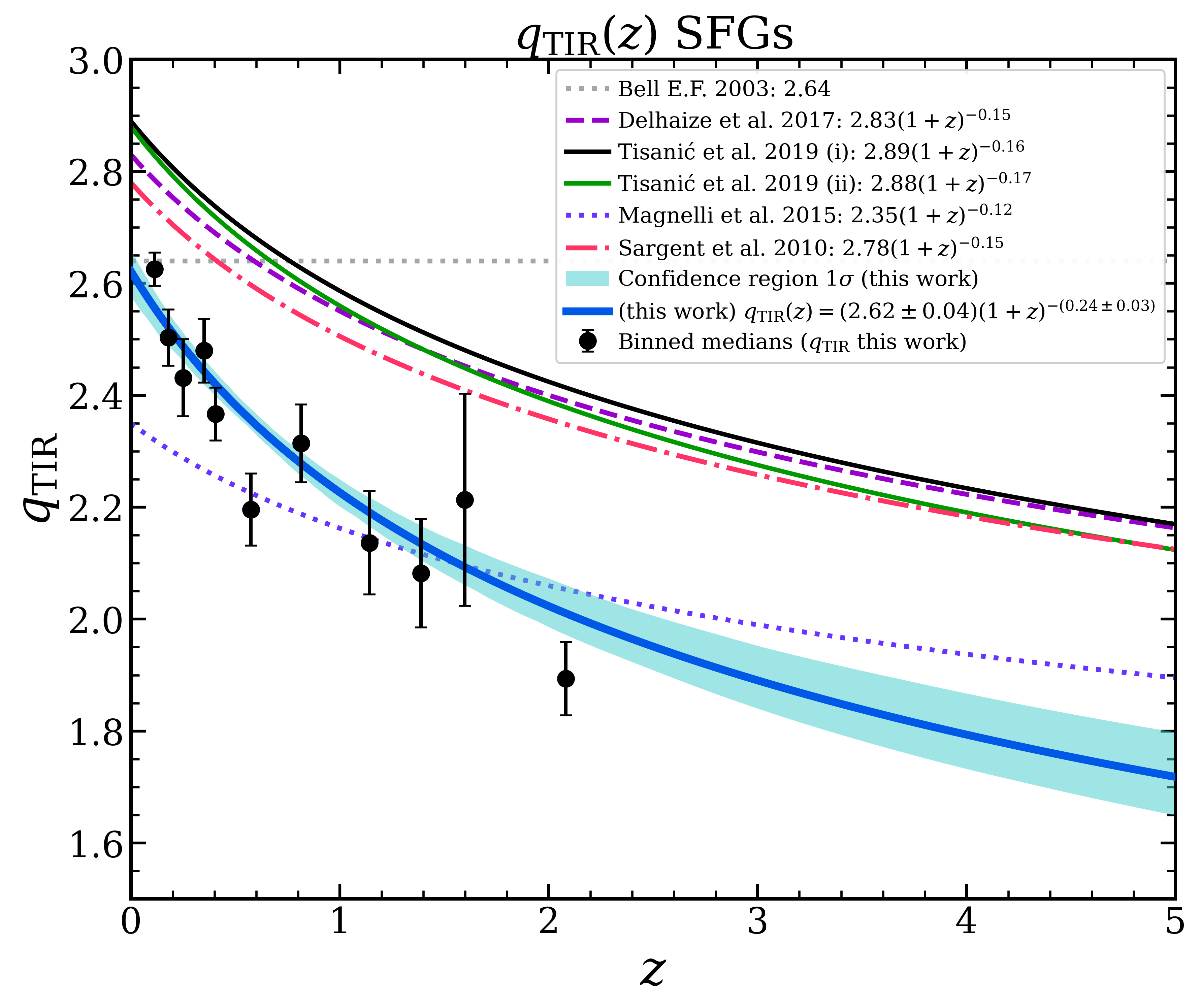}
    \caption{Infrared--radio correlation $q_{\mathrm{TIR}}$ as a function of redshift for the SFG population. Black points show the binned median values, $\tilde{q}_{\mathrm{TIR}}$, with their uncertainties. The solid blue curve shows the best-fit power-law relation derived in this work, with the shaded region indicating its $1\sigma$ confidence interval. For comparison, literature relations are shown, including \citet{Bell2003}, \citet{Sargent2010}, \citet{Magnelli2015}, \citet{Delhaize2017} and the two $q_{\mathrm{TIR}}(z)$ relations presented by \citet{tisanic2019}.}
    \label{fig:qtir}
\end{figure}

To maximise the statistical sample size, we compute $q_{\mathrm{TIR}}$ for the full clean star-forming galaxy sample (CSFG; Sect.~\ref{sec:sample}) rather than the HSFG subsample alone, from $L_{\mathrm{TIR}}$ and the radio luminosity at rest-frame 1.4\,GHz. The latter is derived from the observed 144\,MHz flux density by extrapolating from the corresponding rest-frame frequency, $144(1+z)$\,MHz, to 1.4\,GHz using the BPL-averaged spectral index. We adopt $\alpha_1=0.49$, $\alpha_2=0.90$ and $\nu_{\rm b}=3.6$\,GHz (from Sect.~\ref{sec:hsfg_results}). Using the standard two-point spectral-index definition in $\log S_\nu$--$\log \nu$ space, and applying it to the BPL radio SED of \citet[][Eq.~3]{tisanic2019}, we obtain
\begin{equation}
\bar{\alpha}_{\rm BPL}(z)=
\frac{
\alpha_1 \log_{10}\!\left[\frac{\nu_{\rm b}}{144(1+z)}\right]
+
\alpha_2 \log_{10}\!\left(\frac{1400}{\nu_{\rm b}}\right)
}{
\log_{10}\!\left[\frac{1400}{144(1+z)}\right]
}.
\end{equation}
Using the standard flux--luminosity relation and radio \(K\)-correction for \(S_\nu\propto\nu^{-\alpha}\) \citep[e.g.][]{Hogg1999, Smolcic2017a, Novak2017}, the radio luminosity conversion is therefore computed as
\begin{equation}
L_{1.4} = 4\pi D_{L}^{2}\,S_{144}
\left(\frac{1.4}{0.144}\right)^{-\bar{\alpha}_{\rm BPL}(z)}
(1+z)^{\bar{\alpha}_{\rm BPL}(z)-1},
\end{equation}
where the term $\left(1.4/0.144\right)^{-\bar{\alpha}_{\rm BPL}(z)}$ accounts for the spectral extrapolation from $144(1+z)$\,MHz to rest-frame 1.4\,GHz and $(1+z)^{\bar{\alpha}_{\rm BPL}(z)-1}$ corresponds to the standard $K$-correction.

Following the maximum-likelihood approach of \citet{CalistroRivera2017}, we fit simultaneously for $q_0$, $\beta$ and the intrinsic scatter $\sigma_{\rm int}$ by minimising
\begin{equation}
-\ln\mathcal{L} =
\sum_i
\left[
\frac{
\left(q_i-q_0(1+z_i)^{-\beta}\right)^2
}{
\sigma_{\rm int}^2+\sigma_{q,i}^2
}
+
\ln\left(\sigma_{\rm int}^2+\sigma_{q,i}^2\right)
\right],
\end{equation}
where $\sigma_{q,i}$ is the per-source uncertainty on $q_{\mathrm{TIR}}$, including the contribution from the 144\,MHz flux-density uncertainty and the SED-based $L_{\mathrm{TIR}}$ uncertainty. Parameter uncertainties are estimated through 200 bootstrap realisations. We also verified the stability of the $q_0$ solutions through a profile-likelihood scan.

The redshift evolution of $q_{\mathrm{TIR}}$ is described by a power-law model of the form $q_{\mathrm{TIR}}(z)=q_0(1+z)^{-\beta}$, shown by the blue curve in Fig.~\ref{fig:qtir}, while the shaded region represents the $1\sigma$ confidence region associated with the fit. The best-fit parameters are
$q_0 = 2.62 \pm 0.04$, $\beta = 0.24 \pm 0.03$ and an intrinsic scatter $\sigma_{\rm int} = 0.28 \pm 0.02$ (full statistics are listed in Table~\ref{tab:bins_qtir_sfg} in Appendix~\ref{app:qTIR}). For comparison, \citet{Delhaize2017} reported
$q_{\mathrm{TIR}}(z) = 2.83 (1+z)^{-0.15}$, while \citet{tisanic2019} obtained 
$q_{\mathrm{TIR}}(z) = 2.89 (1+z)^{-0.16}$ and
$q_{\mathrm{TIR}}(z) = 2.88 (1+z)^{-0.17}$ for their two respective sub-samples. We also show the relations from \citet{Magnelli2015},
$q_{\mathrm{TIR}}(z) = 2.35 (1+z)^{-0.12}$, and \citet{Sargent2010}, 
$q_{\mathrm{TIR}}(z) = 2.78 (1+z)^{-0.15}$, together with the local reference value reported by \citet{Bell2003}, $q_{\mathrm{TIR}} = 2.64$.

\section{Discussion}\label{sec:discussion}

\subsection{AGN Radio SED Discussion}
\label{sec:agn_discussion} 

The interpretation of the AGN RSEDs follows the 1.4\,GHz-selected RxAGN framework of \citet{tisanic2020}, extended here by incorporating 144\,MHz data. The additional measurements mainly affect the spectrum below the break frequency, with $\alpha_1=0.24\pm0.15$ and $\alpha_2=1.14\pm0.22$ both consistent with the reference values of 0.28 and 1.16, respectively. A diagnostic VLA+GMRT-only fit, using the same break, gives $\alpha_1 = 0.40 \pm 0.16$, still steeper than in \citet{tisanic2020}, while the SPL fit yields $\alpha_{\rm SPL}=0.75 \pm 0.09$, compared to the reference-study value of $0.64 \pm 0.07$.

The BPL outperforms the SPL across all diagnostics, and we adopt it as the preferred description of the AGN radio SED (see Appendix~\ref{app:model_comparison}). It yields a lower residual scatter ($\sigma_{\rm res}=0.092$ versus $0.245$, a $\sim$62\% reduction), a lower $\chi^2$ on the 20 binned means ($\chi^2_{\rm BPL}=0.53$ versus $\chi^2_{\rm SPL}=23.20$, $\Delta\chi^2=22.67$), rejection of the nested SPL at $>7\,\sigma$ ($F(2,17)=362.7$, $p=1.1\times10^{-14}$), and positive evidence from the Akaike and Bayesian Information Criteria \citep[AIC and BIC, respectively;][]{Burnham2002}, with $\Delta\mathrm{AIC}=18.67$ and $\Delta\mathrm{BIC}=16.68$, both exceeding the conventional threshold of 2. The root-mean-square error (RMSE) decreases from $0.372$ to $0.092$, while the reduced $\chi^2$ drops from $1.22$ to $0.03$, reflecting binned uncertainties dominated by the intrinsic dispersion of the AGN population ($\sigma_{\rm bin}\sim 0.1$--$0.3$) that are typically much larger than the BPL residuals ($\sigma_{\rm res}=0.092$), rather than indicating over-fitting.

The AGN radio SED shows substantial scatter across the data, with a dispersion of $\sigma = 0.421$ and an interquartile range (IQR) of $0.592$. This dispersion reflects the heterogeneous nature of the AGN population, with accretion mode, jet power, magnetic-field geometry, orientation and host-galaxy environment contributing to the observed diversity \citep[e.g.][]{Condon1992,Blundell2000}. The superposition of flat-spectrum cores, steep-spectrum lobes and compact steep-spectrum/gigahertz-peaked-spectrum (CSS/GPS) sources in flux-limited samples \citep{ODea1998} further produces substantial scatter in the ensemble SED. Although selecting RxAGN minimises SF contamination, composite AGN/SF systems cannot be completely excluded, potentially increasing the intrinsic scatter in the derived relations \citep[e.g.][]{Delvecchio2017}.

The curved model, a purely mathematical description with no physical interpretation, and the absorption models allow a low-frequency downturn, potentially due to SSA, free--free absorption (FFA), or mixed AGN sub-populations with different spectral shapes \citep{RybickiLightman1979, Blundell2000}. Relative to the anchored SPL, the SSA-based model provides a statistically significant improvement, with the turnover term reducing the residual sum of squares (F-test $F(1,18)=8.7$, $p=8.7\times10^{-3}$); nonetheless, it remains disfavoured relative to the BPL, with $\Delta\mathrm{AIC}(\mathrm{SSA}-\mathrm{BPL})=+13.1$ and $\Delta\mathrm{BIC}=+12.1$. The two SSA implementations yield turnovers at $\nu_{\rm ssa}=205\pm30$\,MHz and $\nu_1=501\pm91$\,MHz \citep{Pacholczyk1977}, both within the range reported for absorbed or peaked-spectrum AGN ($\sim0.1$--$1$\,GHz; \citealt{ODea1998, Tingay2003, Callingham2017}). The \citet{Pacholczyk1977} model yields $\chi^2_\nu=0.82$ and is likewise disfavoured relative to the BPL, with $\Delta\mathrm{AIC}(\mathrm{Pach}-\mathrm{BPL})=+12.2$ and $\Delta\mathrm{BIC}=+11.2$; the two absorption models are statistically indistinguishable from one another ($|\Delta\mathrm{AIC}|=0.9$). Although both absorption-based models are statistically preferred over an SPL, the BPL remains the best-fitting description overall.

In simple synchrotron ageing models, continuous inverse-Compton and synchrotron losses steepen the electron energy spectrum above a cooling break frequency, producing $\Delta\alpha = 0.5$ between the sub- and super-break regimes \citep{Kardashev1962oct, Kardashev1962dec, JaffePerola1973}. The recovered difference, $\Delta\alpha = \alpha_2 - \alpha_1 \simeq 0.89$, is larger than this canonical expectation, suggesting additional contributions from CSS/GPS sources, mixed FR~I/FR~II morphologies, inhomogeneous magnetic fields and environments, and orientation or beaming effects in jet-dominated sources \citep{ODea1998, Padovani2016}. The RxAGN sample also includes sources without a discernible jet morphology (only 12\% have an FR\,I/II classification; \citealt{Vardoulaki2021a}). Disentangling their contributions would require calculating $\nu_{\rm b}$ for each AGN sub-population, which needs a larger sample than the current COSMOS study can provide.

We validated the adopted point-frequency normalisation against an independent, per-source integrated-flux-density normalisation on the sub-sample of RxAGN with $\geq$3 detected frequencies (324 sources). The two methods recover break frequencies and spectral indices consistent within $1\sigma$.

\subsection{SFG Radio SED Discussion}
\label{sec:sfg_discussion} 

The interpretation of the SFG radio SEDs follows the framework of \citet{tisanic2019}, extended here by incorporating 144\,MHz measurements. Our sample of HSFGs ($\mathrm{SFR} \geq 100\,M_\odot\,\mathrm{yr}^{-1}$) lies at the dust-obscured, infrared-luminous end of the SF population \citep{Casey2014}; given the \citet{Kennicutt1998} conversion adopted for our SFR estimates, this threshold corresponds to $L_{\rm IR}\gtrsim9\times10^{11}\,L_\odot$, at the boundary between the luminous and ultraluminous infrared galaxy (U-LIRG) regimes \citep{Sanders1996}. At the frequencies considered here, the radio continuum is expected to be dominated primarily by synchrotron emission from cosmic-ray electrons accelerated in core-collapse supernova remnants \citep{Chomiuk2011}, with extreme interstellar-medium (ISM) conditions able to further affect the spectral shape \citep{Thompson2006}.

Previous work shows that the HSFG RSED requires a BPL to capture the flattening below the break and the steepening at higher frequencies \citep{tisanic2019}. In this work, the SPL provides a poorer description of the data ($\chi^2_\nu=1.40$, RMSE$=0.111$), whereas the BPL yields an improved fit ($\chi^2_\nu=0.23$, RMSE$=0.046$), corresponding to a $\sim$59\% reduction in RMSE (see Appendix~\ref{app:model_comparison}). A direct comparison on the same binned SED points gives a lower $\chi^2$ for the BPL than for the SPL ($\chi^2_{\rm BPL}=3.46$ versus $\chi^2_{\rm SPL}=23.80$, $\Delta\chi^2=20.34$), and an F-test for the nested SPL model of $F(2,15)=44.1$ and $p=5.3\times10^{-7}$, indicating that the BPL provides a significantly improved fit. The residual scatter decreases from $\sigma_{\rm res}=0.070$ to $0.047$. The information criteria corroborate this, with $\Delta\mathrm{AIC}=16.34$ and $\Delta\mathrm{BIC}=14.55$, both exceeding the conventional threshold of 2. The BPL is therefore preferred by both the fit statistics and the information criteria, over the statistically comparable but purely mathematical curved model. The break frequency at $\nu_{\rm b}=3.6$\,GHz falls within the 1--12\,GHz range where breaks or declines are also reported for local SFGs by \citet{Klein2018}, with a comparable mean slope ($\alpha=0.59\pm0.20$), although the physical origin of such breaks remains unclear.

Fitting a new BPL model to the expanded dataset (Fig.~\ref{fig:hsfg_rsed}) gives a low-frequency slope of $\alpha_1\simeq0.49$, close to the \citet{tisanic2019} value of $\alpha_1\simeq0.42$, with $\alpha_2=0.90$. The resulting spectral-index difference is $\Delta\alpha=\alpha_2-\alpha_1\simeq0.41$, below the canonical $\Delta\alpha=0.5$ expected for a continuously injected electron population undergoing synchrotron/radiative ageing \citep{Kardashev1962oct, Kardashev1962dec, JaffePerola1973} and smaller than the AGN value of $\Delta\alpha\simeq0.89$. A single power-law fit to the same binned means yields $\alpha_{\rm SPL}=0.62 \pm 0.04$, as expected for a model that cannot capture the spectral break. A sensitivity test comparing the fit obtained using detections only with that including both detections and upper limits at 144\,MHz shows that the spectral slopes change only marginally, with the detections-only fit yielding $\alpha_1 = 0.61 \pm 0.08$ and $\alpha_2 = 0.92 \pm 0.12$.

Below the break, the \citet{tisanic2019} slope gives a mean residual of $0.033$ and a weighted rms of $0.667$ across the low-frequency bins, whereas the refined slope reduces these to $-0.010$ and $0.534$, respectively. Interpreting the population-averaged low-frequency spectral slope as a tracer of the injection spectrum of cosmic-ray electrons, the refined value $\alpha_1\simeq0.49$ corresponds to an electron energy index $p\simeq1.98$ under the synchrotron relation $\alpha=(p-1)/2$, consistent with the canonical $p\approx2$--2.2 predicted by diffusive shock acceleration at strong shocks, such as those produced by supernova remnants \citep{Vink2004, Reynolds2010}, although the smaller-than-canonical $\Delta\alpha$ may indicate that the population has not yet reached the fully evolved continuous-injection spectral shape \citep{JaffePerola1973}.

We also tested two SSA-motivated models for the SFG population. The first gives $\alpha_{\rm SSA}=0.74\pm0.06$ and $\nu_{\rm SSA}=187\pm23$~MHz; as for the AGN, the turnover provides a statistically significant improvement over the anchored SPL (F-test $F(1,16)=12.4$, $p=2.9\times10^{-3}$), but the model remains disfavoured relative to the BPL, with $\Delta\mathrm{AIC}(\mathrm{SSA}-\mathrm{BPL})=+8.0$ and $\Delta\mathrm{BIC}(\mathrm{SSA}-\mathrm{BPL})=+7.1$. The \citet{Pacholczyk1977} SSA fit places the turnover at $343\pm41$\,MHz with $\chi^2_\nu=0.90$ and is likewise disfavoured, with $\Delta\mathrm{AIC}(\mathrm{Pach}-\mathrm{BPL})=+8.9$ and $\Delta\mathrm{BIC}=+8.0$; the two absorption models are statistically indistinguishable from one another ($|\Delta\mathrm{AIC}|=0.9$). Although both absorption-based models are statistically preferred over a simple power law, consistent with a low-frequency turnover linked to absorption in dense SF environments, the BPL remains the best-fitting description overall.

These results indicate that the low-frequency behaviour of the average SFG radio spectrum remains weakly constrained. At frequencies below $\sim1$\,GHz, curvature in the radio spectra of SFGs can arise from several mechanisms, including absorption processes such as FFA in dense star-forming regions and SSA, intrinsic curvature of the synchrotron component driven by energy-dependent cosmic-ray losses and the superposition of multiple SF components with different spectral properties \citep{Condon1992, RybickiLightman1979, Blundell2000, CalistroRivera2017, Tabatabaei2017}. Variations in the non-thermal spectral shape have also been linked to the level of SF activity. In high-SFR galaxies, the injection of young cosmic-ray electrons, together with strong magnetic fields, can modify the synchrotron spectrum and alter the observed spectral slope \citep{Tabatabaei2017, Tabatabaei2025}. Through detailed radio SED modelling of starburst galaxies, \citet{Galvin2018} showed that FFA distributed across multiple SF regions can produce curvature in the integrated radio spectrum and contribute to a low-frequency turnover.

An equivalent cross-validation on the HSFG sub-sample with $\geq$3 detected frequencies (76 sources) likewise recovers break frequencies and spectral indices consistent within $1\sigma$ between the point-frequency and integrated-flux methods, supporting the adopted break against the choice of normalisation.

The implications of the revised radio SED are also reflected in the IRRC, the empirical link between SF and radio emission in galaxies. Fig.~\ref{fig:qtir} shows the redshift evolution of $q_{\mathrm{TIR}}$, compared to \citet{Sargent2010, Magnelli2015, Delhaize2017, tisanic2019}. Using the BPL-based radio conversion described in Sect.~\ref{sec:qtir_hsfg}, we find $q_{\rm TIR}(z)=(2.62\pm0.04)(1+z)^{-0.24\pm0.03}$ with $\sigma_{\rm int}=0.28\pm0.02$. This is broadly consistent with the declining trends reported in the literature, although it is steeper than most previous 1.4\,GHz measurements. This may partly reflect the use of a redshift-only fit, since studies including mass-, luminosity- or gas-surface-density-dependent terms find weaker apparent redshift evolution \citep{Delvecchio2021, Molnar2021, Yoon2024, Moloko2025}. The shallow depth of the 144 MHz observations also favours radio-brighter sources and can therefore bias the sample towards lower $q_{\rm TIR}$ values \citep{Sargent2010}. This decline is nominally in tension with \citet{Murphy2009}, who predict an increasing $q_{\mathrm{TIR}}$ with redshift. \citet{tisanic2019} find the same tension persists under the broken power-law $K$-correction adopted here, disfavouring \citet{Delhaize2017}'s suggestion that a single power-law $K$-correction could produce a spurious trend. They further show that the differing $q_{\mathrm{TIR}}$--$z$ evolution between disc- and spheroid-dominated SFGs \citep{Molnar2018} is not attributable to differences in radio-SED shape ($<1\sigma$), consistent with a population-mixture origin: the spheroid-dominated decline reflects residual AGN activity, while disc-dominated galaxies show little evolution. Our HSFG selection applies an analogous radio-excess cut (Sect.~\ref{sec:sample}) but carries no morphological information, so similar contamination could persist in our sample.

\subsection{Limitations and Challenges}

Despite the improvements from the LOFAR 144\,MHz extension, several limitations should be considered when interpreting our results. First, the LOFAR and GMRT radio maps have poorer angular resolution than the VLA data, while the elongated LOFAR synthesised beam can distort the apparent morphology of radio sources. These effects do not necessarily bias well-measured integrated flux densities, but they complicate the separation, deconvolution and cross-matching of blended or extended emission and may therefore affect flux measurements and source identification for complex radio sources. For the 144\,MHz value-added catalogue used in this work, we addressed these issues through the deblending and masking procedures discussed in Sect.~\ref{sec:masking} and Appendix~\ref{app:crossmatching}, including Figs.~\ref{fig:LOFAR_crossmatch_all} and~\ref{fig:LOFAR_crossmatch_appendix}.

Additional scatter in the radio SEDs may arise from both AGN morphology and environment. The AGN scatter discussed in Sect.~\ref{sec:agn_discussion} is supported by COSMOS-specific high-resolution data. Very Long Baseline Interferometry (VLBI) observations reveal compact radio cores for only a subset of sources \citep{HerreraRuiz2017}, while a non-negligible fraction comprises multi-component and extended sources at 3\,GHz \citep{Vardoulaki2019}. Large-scale environment may also contribute, since galaxies in COSMOS reside across the cosmic web, including overdense regions such as groups and clusters as well as underdense regions. Recent COSMOS-Web results show that galaxy properties such as stellar mass (SM) and SFR correlate with local overdensity up to $z\sim7$ \citep{Hatamnia2025}, suggesting environmental density may indirectly affect radio spectral properties via SF and AGN activity.

In our 144\,MHz value-added catalogue, we identify 248 sources classified as clean SFGs. Of the 306 HSFGs used for the radio SED construction by \citet{tisanic2019}, only 49 are matched to our 144\,MHz value-added catalogue, corresponding to $\sim16.0\%$ of the HSFGs RSED sample and $\sim19.8\%$ of the clean SFG population identified in our 144\,MHz value-added catalogue. As a consequence, the low-frequency SED bins are dominated by upper limits rather than detections and the derived SED shape at rest-frame frequencies below $\sim1$\,GHz relies heavily on the survival analysis treatment.

Point-frequency normalisation is only reliable when $\nu_{\rm norm}$ lies above the population break, as is the case here; below it, the fit collapses to the grid edge with degenerate slopes. We confirm this holds through both an extended test of $\nu_{\rm norm}$ choices and an independent integrated-flux-density normalisation, the latter used only as a cross-check since it is computable for a minority of sources (59\%/25\% with $\geq$3 detected frequencies). The break location should therefore be read as characteristic of the population rather than a precisely localised value, reflecting the limited grid-search resolution and the diversity discussed above.

\section{Conclusions and Outlook}
\label{sec:conclusions}

This study adds additional constraints towards low frequencies on the average radio SEDs of RxAGN and HSFGs in the COSMOS field using LOFAR 144\,MHz, GMRT 325 and 610\,MHz, VLA-COSMOS 1.4 and 3\,GHz data, evaluating how the LOFAR extension refines the spectral slopes and improves our understanding of the physical processes governing radio emission. Incorporating the 144\,MHz LOFAR data extends the frequency coverage and supports that a BPL model better describes the average radio SEDs than a single power law for both populations (Sect.~\ref{sec:agn_discussion}, \ref{sec:sfg_discussion}). The revised slopes are $\alpha_1 = 0.24 \pm 0.15$ and $\alpha_2 = 1.14 \pm 0.22$ for AGN, and $\alpha_1 = 0.49 \pm 0.07$ and $\alpha_2 = 0.90 \pm 0.13$ for SFGs, both consistent with the values reported by \citet{tisanic2020} and \citet{tisanic2019}. The corresponding break frequencies are $\nu_{\rm b} = 4.0^{+0.5}_{-0.5}$\,GHz for AGN, matching the value found by \citet{tisanic2020}, and $\nu_{\rm b} = 3.6^{+1.1}_{-0.6}$\,GHz for HSFGs.

For both populations, the BPL remains the best-fitting description overall, preferred by AIC/BIC over the tested absorption models (\citealt{Pacholczyk1977} SSA; Sects.~\ref{sec:agn_discussion}, \ref{sec:sfg_discussion}), although F-tests show the absorption-based turnover significantly improves on a simple power law. The scatter in the data and LOFAR beam limitations prevent us from distinguishing between competing low-frequency absorption mechanisms. The revised radio SEDs also update the infrared--radio correlation, yielding $q_{\rm TIR}(z)=(2.62\pm0.04)(1+z)^{-0.24\pm0.03}$ with $\sigma_{\rm int}=0.28\pm0.02$ for the SFG population.

Looking ahead, next-generation facilities will extend current surveys to much fainter flux densities. The Square Kilometre Array (SKA; \citealt{Carilli2004, Dewdney2009, Norris2013}), including SKA-Low and SKA-Mid, will provide the angular resolution and sensitivity to probe the radio sky down to nanojansky (nJy) depths \citep{Sokolowski2022}. Complementary wide-area surveys such as DSA-2000 \citep{Hallinan2019} are expected to reach sub-$\mu$Jy depths and potentially increase the known radio-source population by $\geq10^3$ or more.

Anticipated LOFAR 60~MHz data, together with future circular-beam re-imaging, will directly test the spectral curvature suggested by the current absorption fits and examine whether the low-frequency downturn is a genuine feature of the average radio SEDs. As radio SED analyses expand in frequency coverage and sample size, the methodology developed here can be applied to larger, independent survey fields to test the robustness and universality of these results.

\begin{acknowledgements}
ET acknowledges support from the ANID CATA-BASAL program FB210003, and FONDECYT Regular 1241005 and 1250821.
\end{acknowledgements}

 \bibliographystyle{aa}
   \bibliography{refs}

\clearpage
\begin{appendix}

\section{Additional Figures}
\label{app:additional_figures}

\begin{figure}[!ht]
  \centering
  \includegraphics[width=\columnwidth]{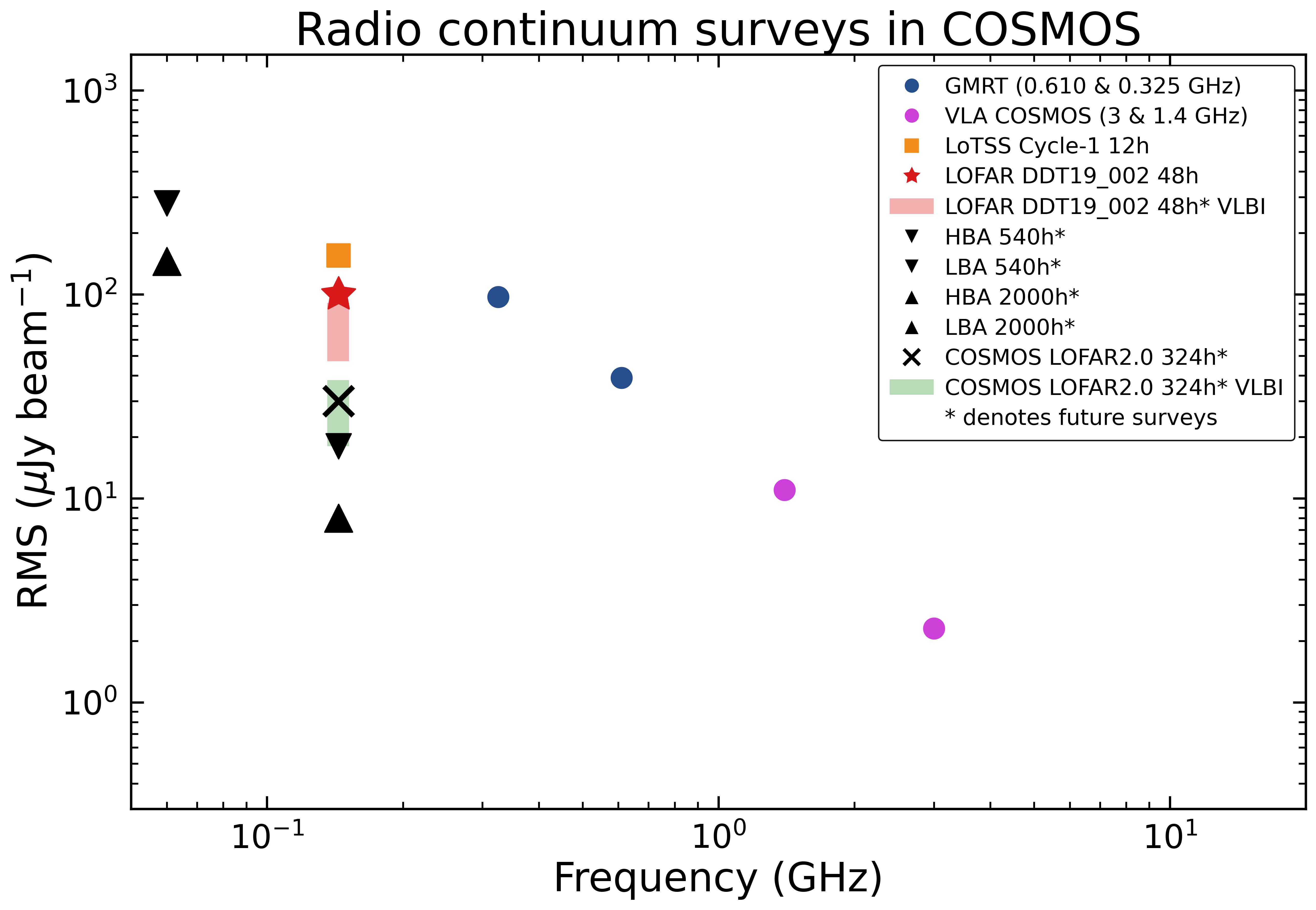}
  \caption{Comparison of radio continuum surveys in the COSMOS field as a function of observing frequency (GHz) and rms sensitivity ($\mu$Jy\,beam$^{-1}$), both shown on log scales. Different symbols and colours correspond to individual survey programmes, including GMRT (0.325 and 0.610 GHz), VLA-COSMOS (1.4 and 3\,GHz), LoTSS Cycle-1, LOFAR DDT19\_002, and planned COSMOS LOFAR 2.0 observations (ECOLE -- PI: Vardoulaki). Shaded regions indicate the expected performance when incorporating VLBI capabilities. Surveys marked with an asterisk denote future or planned observations.}
  \label{fig:surveys}
\end{figure}

Fig.~\ref{fig:surveys} presents an overview of selected past, ongoing, and forthcoming radio continuum surveys in the COSMOS field, contextualising the frequency coverage and sensitivity of the data used in this work relative to current and future observations. The diagram displays the achieved or expected rms sensitivity as a function of observing frequency.

\section{Construction of the 144\,MHz value-added catalogue and Cross-matching with additional catalogues}
\label{app:crossmatching}

This appendix describes the cross-matching and flux-correction procedure applied to the LOFAR catalogue constructed in this work. A brief summary is provided in Sect.~\ref{sec:masking}, while here we present the full algorithm together with an illustrative example. This procedure is necessary because the LOFAR masks trace extended low-frequency emission at relatively low angular resolution and therefore a single mask can include multiple blended components. The cross-matching and flux-correction steps are designed to make the adopted source position and 144\,MHz flux density correspond as closely as possible to the central radio galaxy used in the subsequent RSED analysis.

\subsection*{Construction of the LOFAR mask catalogue}
\label{app:lofarmaskconstr}

The LOFAR mask catalogue used in this study is based on the 144\,MHz mosaic obtained from the 48-hour observation of the COSMOS field (PI: Vardoulaki; project DDT19\_002). Starting from the final mosaic image, we generated a binary map by applying a $4.5\sigma$ detection threshold corresponding to $450~\mu$Jy\,beam$^{-1}$ (see Fig.~\ref{fig:lofar144_map}). 

This procedure identifies contiguous regions of emission, hereafter referred to as \textit{masks}. Each mask is treated as a single LOFAR-detected radio source. For every mask we measured the integrated flux density (obtained by summing all pixel values inside the mask) and the projected area of the region in pixels, and the source centre defined as the celestial coordinates (RA, Dec) of the pixel with the maximum flux density within the mask (peak pixel).

These quantities form the basis of the initial LOFAR mask catalogue used throughout this work. At the adopted $4.5\sigma$ threshold, corresponding to $450~\mu$Jy\,beam$^{-1}$, this procedure identifies 2462 initial LOFAR mask regions across the mosaic. In addition, the masks were exported as DS9 region files in order to visually verify the segmentation of the emission and the placement of the source centres. An example of two LOFAR-detected regions is shown later in Fig.~\ref{fig:LOFAR_only}, where sources with IDs 1930 and 1925 are identified. In this representation the centres of the sources correspond to the peak-flux pixels inside each mask.

\subsection*{Reliability assessment}
\label{app:catalogreliability}

The adopted $4.5\sigma$ threshold was selected through a reliability assessment of the initial LOFAR mask catalogue. Calibration residuals and sidelobes around bright sources are a well-known feature of LOFAR images \citep{Shimwell2022, Tasse2021} and may produce spurious detections when a uniform flux-density threshold is applied across the full mosaic. To quantify this effect and justify the adopted threshold, the binary-mask detection algorithm was applied to the LOFAR mosaic at nine flux-density thresholds between 100 and 500\,$\mu$Jy\,beam$^{-1}$. At each threshold, the detected regions were cross-matched with the VLA 3\,GHz Counterpart catalogue \citep{Smolcic2017a}, the Super-deblended catalogue (created with the methodology explained in \citealt{Shuowen2018,Liu2018}) and the PyBDSF \citep{Mohan2015} source catalogue (generated from the 144\,MHz mosaic through a two-pass source-extraction procedure), using the pixel-footprint matching described below.

\begin{figure}[!ht] \centering 
 \includegraphics[width=\columnwidth]{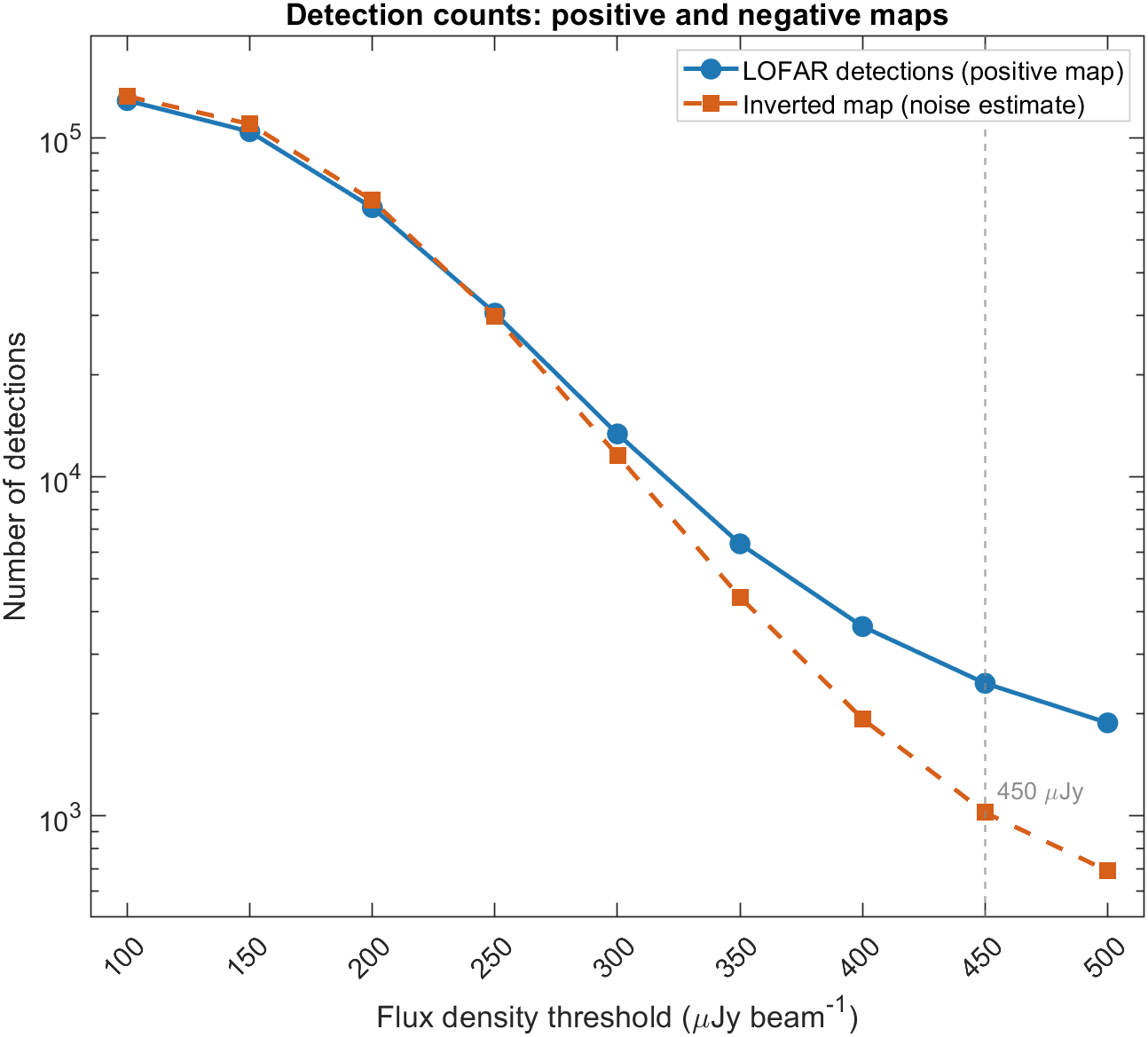} 
 \caption{Number of detections in the positive (blue) and inverted (orange) LOFAR mosaic as a function of flux-density threshold. At the adopted $4.5\sigma$ threshold of $450\,\mu$Jy\,beam$^{-1}$ (dashed line), the positive map yields $N_{\rm pos}=2462$ and the inverted map yields $N_{\rm neg}=1024$ detections.} 
 \label{fig:lofar_counts} 
\end{figure}

\begin{figure}[!ht] \centering 
 \includegraphics[width=\columnwidth]{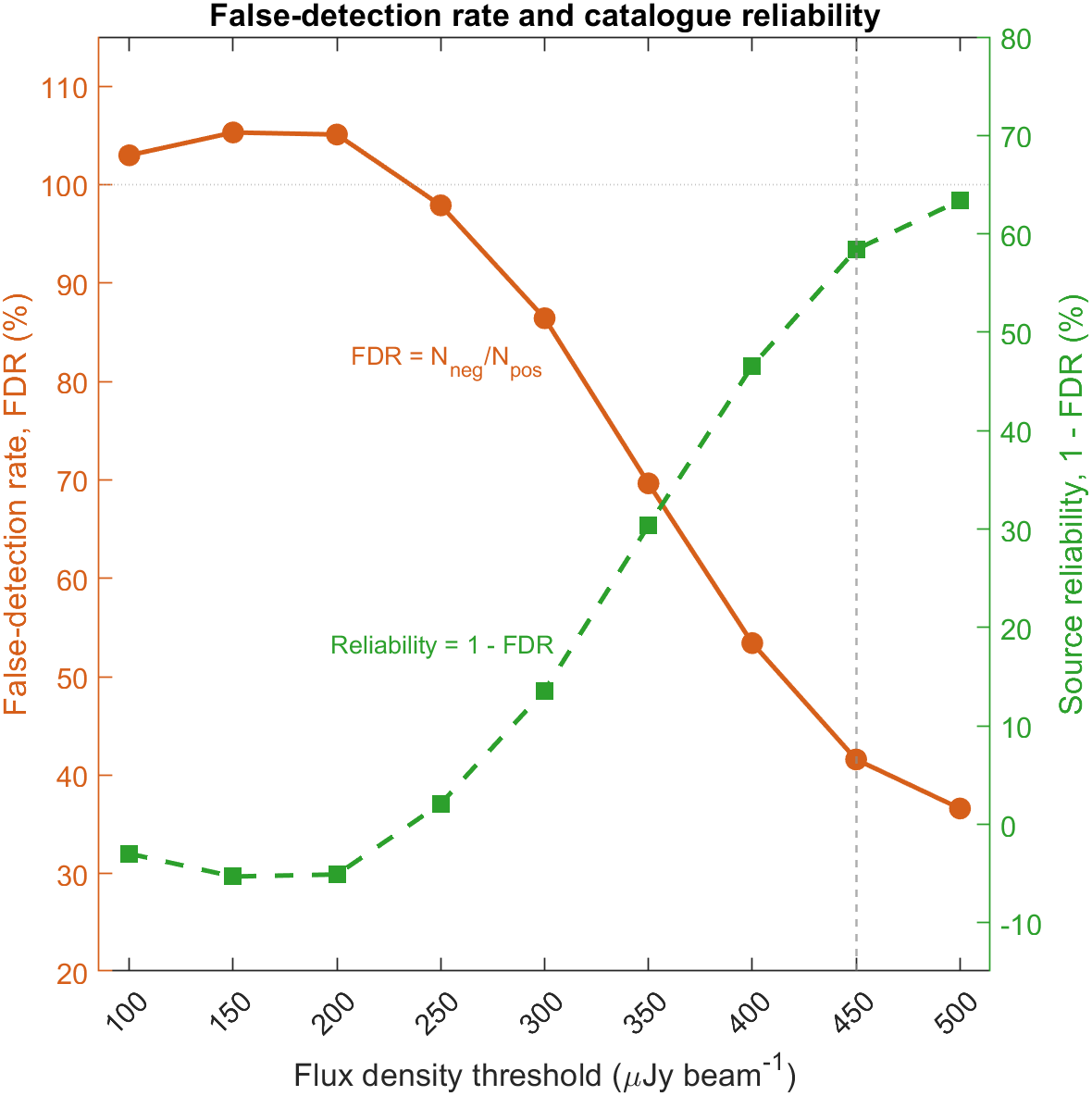} 
 \caption{False-detection rate ($\mathrm{FDR}=N_{\rm neg}/N_{\rm pos}$, orange) and catalogue reliability ($1-\mathrm{FDR}$, green) as a function of flux-density threshold. The vertical dashed line marks the adopted $4.5\sigma$ threshold of $450\,\mu$Jy\,beam$^{-1}$.} 
 \label{fig:lofar_fdr} 
\end{figure}

The negative-image false-detection rate (FDR) was estimated by applying the same detection algorithm to the inverted LOFAR mosaic. At the adopted threshold of $450\,\mu$Jy\,beam$^{-1}$, the negative image yields $N_{\rm neg}=1024$ detections, compared to $N_{\rm pos}=2462$ in the positive image (Fig.~\ref{fig:lofar_counts}), corresponding to FDR\,$=N_{\rm neg}/N_{\rm pos}=41.6\%$ (Fig.~\ref{fig:lofar_fdr}). This value should be regarded as an upper limit to the true noise contribution, since LOFAR images are not purely Gaussian. Amplitude calibration residuals produce negative artefacts, or negative bowls, around bright sources, which inflate the number of detections in the inverted image beyond that expected from symmetric noise fluctuations alone. The raw FDR therefore overestimates the actual contamination of the final science sample. A lower threshold of $350\,\mu$Jy\,beam$^{-1}$ was also considered, but rejected owing to its substantially higher FDR (69.6\% versus 41.6\%).

\begin{figure}[!ht] \centering 
 \includegraphics[width=\columnwidth]{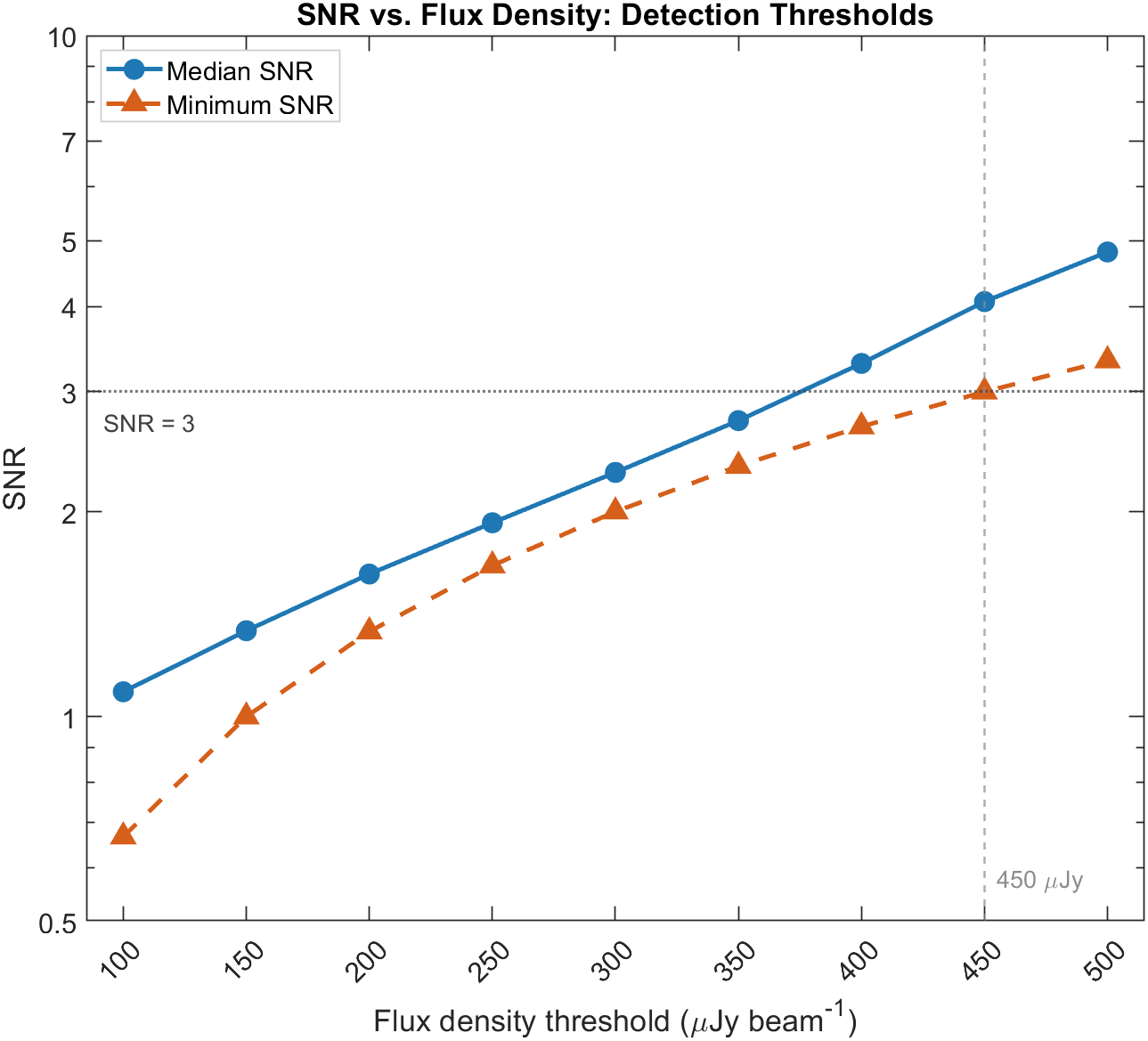} 
 \caption{Median (blue circles) and minimum (orange triangles) signal-to-noise ratio (SNR) of LOFAR detections as a function of flux-density threshold. The dotted horizontal line marks SNR\,=\,3, and the vertical dashed line marks the adopted $4.5\sigma$ threshold of $450\,\mu$Jy\,beam$^{-1}$. At the $5\sigma$ threshold ($500\,\mu$Jy\,beam$^{-1}$), the median SNR is 4.8.} 
 \label{fig:lofar_snr} 
\end{figure}

The artefact population is nevertheless well separated from the reliable source population. Unmatched detections are strongly clustered around bright sources and near the mosaic boundaries (see right Fig.~\ref{fig:lofar144_map}). The unmatched fraction rises from $\sim 30\%$ at separations $d > 100\arcsec$ from bright sources with peak $\mathrm{SNR} > 15$ to $\sim 70\%$ within $d < 30\arcsec$, and reaches comparable values within $200\arcsec$ of the image edge. The same population is concentrated at low signal-to-noise ratio: the unmatched fraction is $76.8\%$ for $\mathrm{SNR} \in [3,4)$, decreasing to $47.0\%$ for $\mathrm{SNR} \in [4,5)$ and $23.4\%$ for $\mathrm{SNR} \in [8,10]$. At higher significance ($\mathrm{SNR} > 10$) the unmatched fraction stabilises at $\sim 20$--$23\%$, reflecting genuine radio sources that lack VLA~3\,GHz or photometric counterparts rather than noise artefacts. In total, $82.1\%$ of the $N_{\rm unm} = 1347$ unmatched detections (1106 out of 1347) have $\mathrm{SNR} < 5$ (Fig.~\ref{fig:lofar_snr}).

These low-SNR objects are also morphologically inconsistent with genuine extragalactic emission: unmatched sources have a median mask area of $0.11$~synthesised beams with $90.1\%$ covering less than one beam, compared to matched sources whose median area is $0.82$~beams with $57.0\%$ classified as sub-beam compact. These spatial, SNR-based and morphological diagnostics consistently indicate that the unmatched detections at low SNR are dominated by calibration residuals and noise spikes rather than genuine extragalactic radio sources. This is consistent with the 11--14\% of new sources between 250 and 400\,$\mu$Jy\,beam$^{-1}$ being predominantly spurious rather than genuine sources missed by the $4.5\sigma$ cut.

\begin{figure}[!ht] 
 \centering \includegraphics[width=\columnwidth]{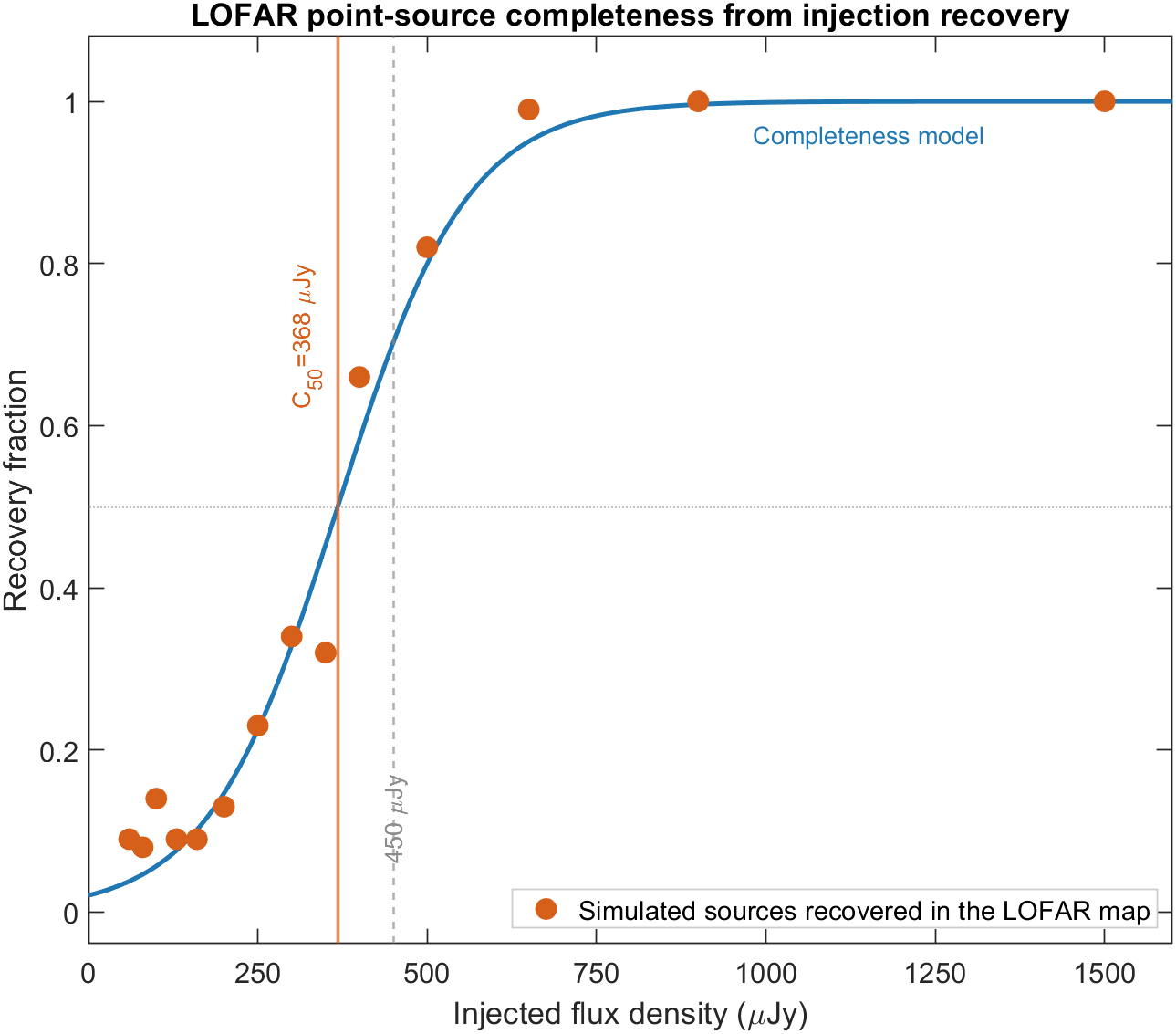} 
 \caption{Point-source injection-recovery completeness as a function of injected flux density. The sigmoid model (blue curve) gives a 50\% completeness level of $C_{50}=368\,\mu$Jy\,beam$^{-1}$ (orange vertical line). The vertical dashed line marks the adopted $4.5\sigma$ threshold of $450\,\mu$Jy\,beam$^{-1}$.} 
 \label{fig:lofar_completeness} 
\end{figure}

\begin{figure}[!ht] 
 \centering \includegraphics[width=\columnwidth]{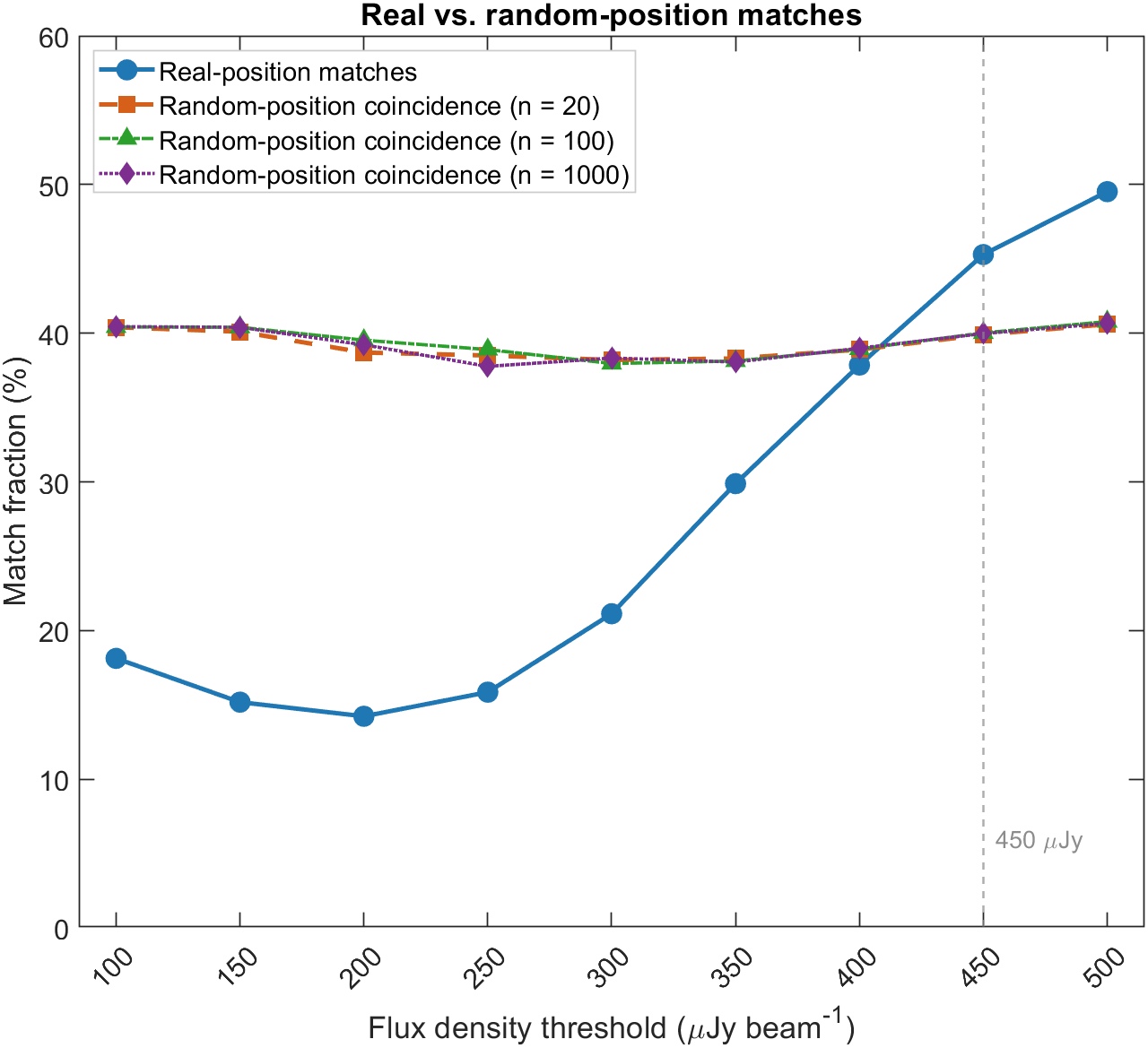} 
 \caption{Fraction of LOFAR detections matched to the VLA 3\,GHz Counterpart, Super-deblended or PyBDSF catalogue as a function of flux-density threshold, for real source positions (blue) and for positions shifted by random offsets of 30--60\arcsec\ ($n=20$, orange; $n=100$, green; $n=1000$ realisations, purple). The vertical dashed line marks the adopted $4.5\sigma$ threshold.} 
 \label{fig:lofar_randshift} 
\end{figure}

The positional agreement of the cross-matched sources provides an independent validation of the catalogue. For the 874 LOFAR detections matched to the VLA 3\,GHz Counterpart catalogue, the median angular separation between the LOFAR peak-pixel position and the VLA position is $1.58\arcsec$, with 68th- and 90th-percentile offsets of $2.15\arcsec$ and $3.90\arcsec$, respectively. Moreover, 96.3\% of the counterpart pairs lie within half the LOFAR synthesised beam and 99.1\% within one full beam. This level of positional agreement rules out chance coincidences as the dominant origin of the associations and confirms that the cross-matched detections are physically associated with higher-resolution radio or multiwavelength sources.

The adopted threshold of $450\,\mu$Jy\,beam$^{-1}$, corresponding to $4.5\sigma$ relative to the global rms noise, is also supported by the threshold sensitivity tests. An injection-recovery experiment with 100 synthetic point sources gives a 50\% completeness flux density of $C_{50}=368\,\mu$Jy\,beam$^{-1}$ (Fig.~\ref{fig:lofar_completeness}), placing the adopted threshold slightly above the 50\% completeness level. In addition, a random-position spuriousness test shows that below $450\,\mu$Jy\,beam$^{-1}$ the genuine matching excess, defined as the real match rate minus the match rate obtained after random positional shifts of 30--60\arcsec, is negative. At $450\,\mu$Jy\,beam$^{-1}$ this excess becomes positive, reaching $+5.4$ percentage points, i.e.\ a factor of $\sim1.14$ above the random-shift baseline (Fig.~\ref{fig:lofar_randshift}; $n=20$ is already converged, since the excess changes by $<0.2$ percentage points at $n=100$ and $n=1000$). The incremental detections added by lowering the threshold below this value are therefore dominated by image noise, with only 11--14\% of the new sources between 250 and 400\,$\mu$Jy\,beam$^{-1}$ matched to the VLA 3\,GHz Counterpart, Super-deblended or PyBDSF catalogue, compared to 45.3\% at the adopted $4.5\sigma$ threshold.

Increasing the threshold to $5\sigma$, or 500\,$\mu$Jy\,beam$^{-1}$, would reduce the raw FDR from 41.6\% to 36.6\%, an improvement of only 5 percentage points. This gain is negligible once the cross-matching requirement is applied, since the effective FDR of the science sample is already substantially reduced. The completeness cost is considerably larger. A total of 580 detections present at $4.5\sigma$ are absent at $5\sigma$, including 183 sources with direct VLA and/or photometric catalogue counterparts, corresponding to a loss of 16.4\% of the confirmed genuine source population. The same conclusion is obtained from the $F_1$ score, defined as $F_1=2PR/(P+R)$, where $P$ is the fraction of detections with a matched external counterpart (a proxy for precision) and $R$ is completeness relative to the 450\,$\mu$Jy\,beam$^{-1}$ baseline (by construction $R=1$ at that threshold). At $3.5\sigma$, $P=0.299$; at $4.5\sigma$, $P=0.453$, $R=1.000$, and $F_1=0.623$, while at $5\sigma$, $P=0.495$, $R=0.836$, and $F_1=0.622$. The two values are comparable, showing that the higher threshold does not improve the match quality relative to the adopted baseline, while removing a non-negligible fraction of genuine science targets.

We therefore adopt $4.5\sigma$, corresponding to $450\,\mu$Jy\,beam$^{-1}$, as the optimal detection threshold for the LOFAR mask catalogue. Although the negative-image test gives a raw FDR of 41.6\%, the unmatched detections are confined to the low-SNR, sub-beam, artefact-dominated regime and are excluded from the final science sample because they lack reliable high-resolution counterparts and redshift information. The 1085 sources retained in the value-added catalogue each have a confirmed VLA 3\,GHz or Super-deblended association, and the effective false-detection rate of the sample is therefore consistent with being negligible.

\subsection*{Treatment of Giant Radio Galaxies} \label{app:grgtreatment}

After fixing the adopted detection threshold, two GRGs serendipitously identified in the COSMOS field by \citet{Delhaize2020} required dedicated handling within the mask-based catalogue construction. These are MGTC~J095959.63+024608.6 ($z = 0.1656$, $D = 2.42$\,Mpc) and MGTC~J100016.84+015133.0 ($z = 0.3363$, $D = 2.04$\,Mpc). With physical sizes well exceeding the canonical GRG threshold of 0.7\,Mpc \citep{Dabhade2020}, each system extends over a large area on the sky and its diffuse lobe emission fragments into multiple distinct connected-emission islands under the binary-mask thresholding scheme. Without dedicated handling, each island would be catalogued as an independent source with a partial flux, severely misrepresenting the total radio luminosity and host position of the AGN. 

All mask regions spatially belonging to each GRG were identified and their 144\,MHz flux densities merged into the central core component. MGTC~J095959.63+024608.6 spans 13 LOFAR mask islands and MGTC~J100016.84+015133.0 spans 5, yielding 18 mask regions across both systems. After merging the lobe flux into the respective cores and removing the 16 non-core masks from the catalogue, the initial count of 2462 LOFAR mask regions is reduced to 2446 entries.

\subsection*{Catalogues used for cross-matching}
\label{app:externalcats}

The LOFAR masks trace any radio emission above the adopted detection threshold, at relatively low angular resolution. Consequently, a single LOFAR mask may contain multiple physical sources that are resolved at higher frequencies or identified with different source-finding techniques. In order to properly identify the central radio source and obtain additional information, such as redshifts and multi-frequency flux densities, we cross-matched the LOFAR masks with both internally generated and external catalogues.

As an additional radio source-finding catalogue, we ran PyBDSF \citep{Mohan2015} on the LOFAR 144\,MHz mosaic using a two-pass source-extraction procedure, producing a PyBDSF-based 144\,MHz catalogue of Gaussian components and sources; the resulting comparison between this independent source-finding method and the mask-based source identification is presented in the data paper (Vardoulaki et al. in prep.). The remaining catalogues used in the cross-matching procedure are external multiwavelength or radio catalogues.

The following datasets were used:

\begin{itemize}
\item the PyBDSF 144\,MHz source-finding catalogue generated from the LOFAR mosaic in this work \citep{Mohan2015}, to be presented in full in the data paper (Vardoulaki et al. in prep.),
\item the VLA 3\,GHz Counterpart catalogue \citep{Smolcic2017a},
\item the catalogue of FR radio sources presented in \citet{Vardoulaki2021a},
\item the Super-deblended catalogue constructed using VISTA $K_s$ priors, supplemented by VLA and ALMA priors \citep{Shuowen2018,Liu2018}.
\end{itemize}

These catalogues provide complementary information. The PyBDSF catalogue identifies radio components directly in the LOFAR image using Gaussian decomposition, while the VLA 3\,GHz Counterpart catalogue benefits from the much higher angular resolution ($0.75^{\prime\prime} \times 0.75^{\prime\prime}$) and sensitivity of the 3\,GHz VLA observations. The Super-deblended catalogue allows the identification of faint sources that may contribute to the emission detected within a LOFAR mask. Fig.~\ref{fig:LOFAR_crossmatch_all} illustrates how the same region of the sky is represented in each catalogue separately, shown against the 144\,MHz LOFAR image for panels (a), (c) and (d), and against the COSMOS 3\,GHz image for panel (b).

\subsection*{Hierarchical cross-matching procedure}
\label{app:hierarchicalcrossmatch}

For each LOFAR mask we searched for all sources from the external catalogues whose coordinates fall within the mask boundaries. This allows us to determine which radio or infrared sources are spatially associated with each LOFAR-detected region. Because several catalogues may contain multiple candidate sources inside the same mask, we implemented a hierarchical matching procedure to determine the most appropriate reference position for each LOFAR source. The procedure follows the steps below.

\begin{enumerate}

\item If an FR radio source from \citet{Vardoulaki2021a} is located within the mask, its coordinates are adopted as the reference RA and Dec of the LOFAR source.

\item If no FR object is present, we examine the VLA 3\,GHz Counterpart catalogue \citep{Smolcic2017a}:
\begin{itemize}
\item if a single VLA 3\,GHz Counterpart source lies within the mask, it is directly associated with the LOFAR source,
\item if multiple Counterpart sources are present, the closest one is selected based on the angular separation from the LOFAR peak-flux position.
\end{itemize}

\item If no Counterpart source is found, the same procedure is applied using the Super-deblended catalogue. When multiple candidates are present, the closest source is again selected.

\end{enumerate}

The angular separation between two sources is calculated as
$d = \sqrt{[(\mathrm{RA}_1 - \mathrm{RA}_2)\cos\bar{\delta}]^2 + (\mathrm{Dec}_1 - \mathrm{Dec}_2)^2}$,
where $\mathrm{RA}_1$, $\mathrm{RA}_2$ and $\mathrm{Dec}_1$, $\mathrm{Dec}_2$ denote the right ascension and declination of the two sources in deg, respectively, and $\bar{\delta}$ is their mean declination.

The PyBDSF catalogue was not used to define the primary reference position, but was matched afterwards to compare the mask-based identification with an independent LOFAR source-finding method. If a source is detected only by the LOFAR masks and the PyBDSF catalogue, but has no counterpart in the Counterpart or Super-deblended catalogues, the match is recorded but excluded from the RSED analysis because no reliable redshift information is available.

\subsection*{Flux density correction for blended sources}
\label{app:fluxcorr}
Once the central counterpart of each LOFAR mask is identified, we correct the measured 144\,MHz flux density for the contribution of additional components located within the same mask. The initial LOFAR flux density is obtained by summing all pixel values within the mask. Since the image pixels are expressed in units of Jy\,beam$^{-1}$, the integrated flux density is converted to Jy by accounting for the number of pixels per synthesised beam:
\begin{equation}
S_{\mathrm{144\,MHz}} =
\frac{\sum_i F_i}{N_{\mathrm{pix/beam}}},
\end{equation}
where $F_i$ is the flux value of each pixel inside the mask and $N_{\mathrm{pix/beam}}$ is the number of image pixels contained within one synthesised beam. However, when multiple Super-deblended sources are present inside the mask, part of this emission may originate from nearby sources unrelated to the main radio galaxy.

To account for this effect, we identify all Super-deblended sources located inside the same LOFAR mask. The central matched source is preserved, while all additional Super-deblended components are treated as secondary contaminants and their catalogued 144\,MHz flux densities are subtracted from the mask-integrated LOFAR flux. These catalogued 144\,MHz flux densities are derived from Gaussian fitting on the LOFAR mosaic. The resulting value is adopted as the corrected LOFAR flux density used in the subsequent analysis.

\subsection*{Illustrative example of the cross-matching procedure}
\label{app:crossmatchexample}

\begin{figure*}[p]
\centering
\begin{subfigure}[t]{0.49\textwidth}
  \centering
  \includegraphics[width=\linewidth]{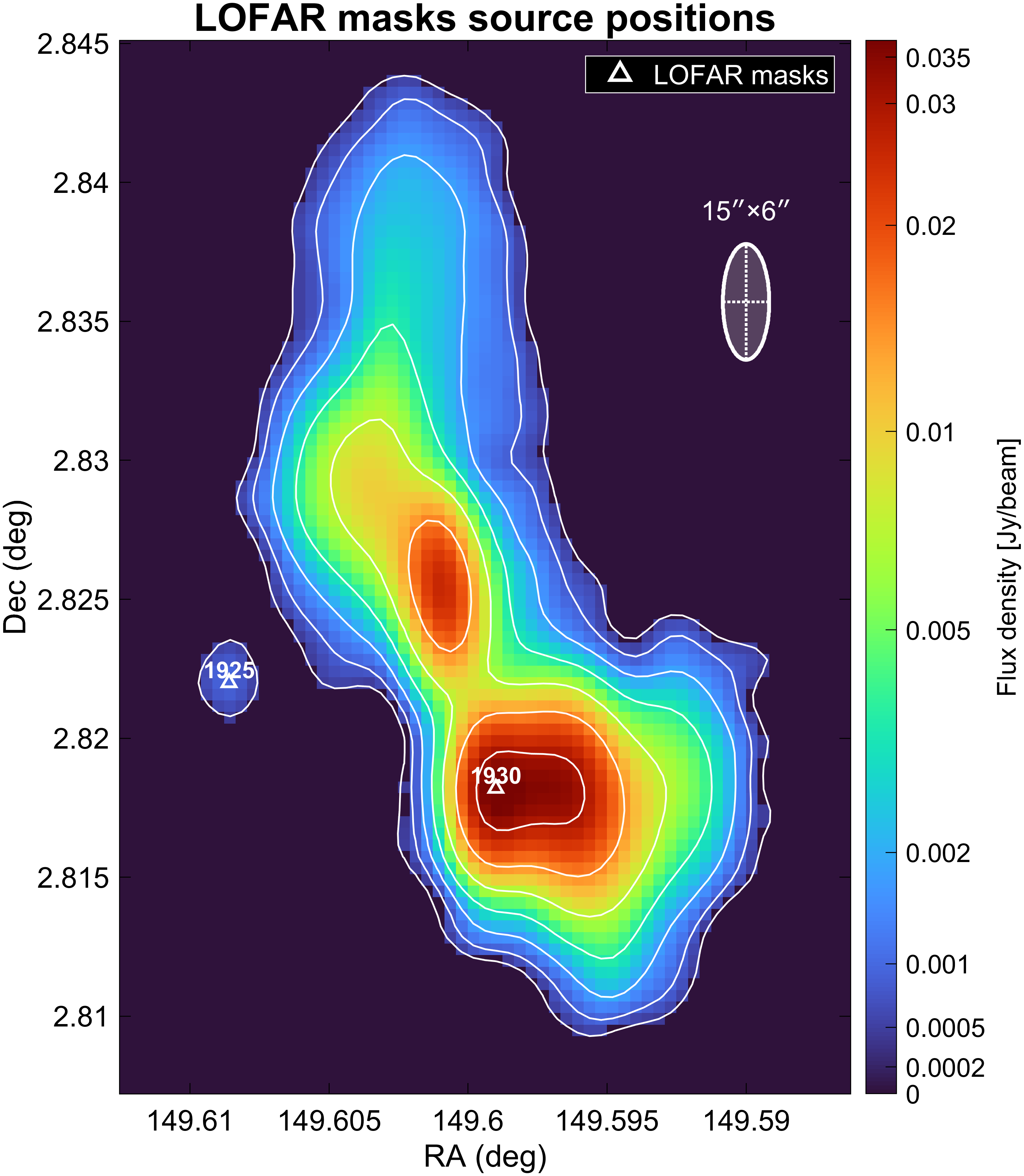}
  \caption{Based on the LOFAR masks and a $4.5\sigma$ threshold ($450\,\mu$Jy\,beam$^{-1}$), two sources are identified (IDs: 1930 and 1925). The source centres are placed at the pixel of maximum flux density within each mask.}
  \label{fig:LOFAR_only}
\end{subfigure}
\hfill
\begin{subfigure}[t]{0.49\textwidth}
  \centering
  \includegraphics[width=\linewidth]{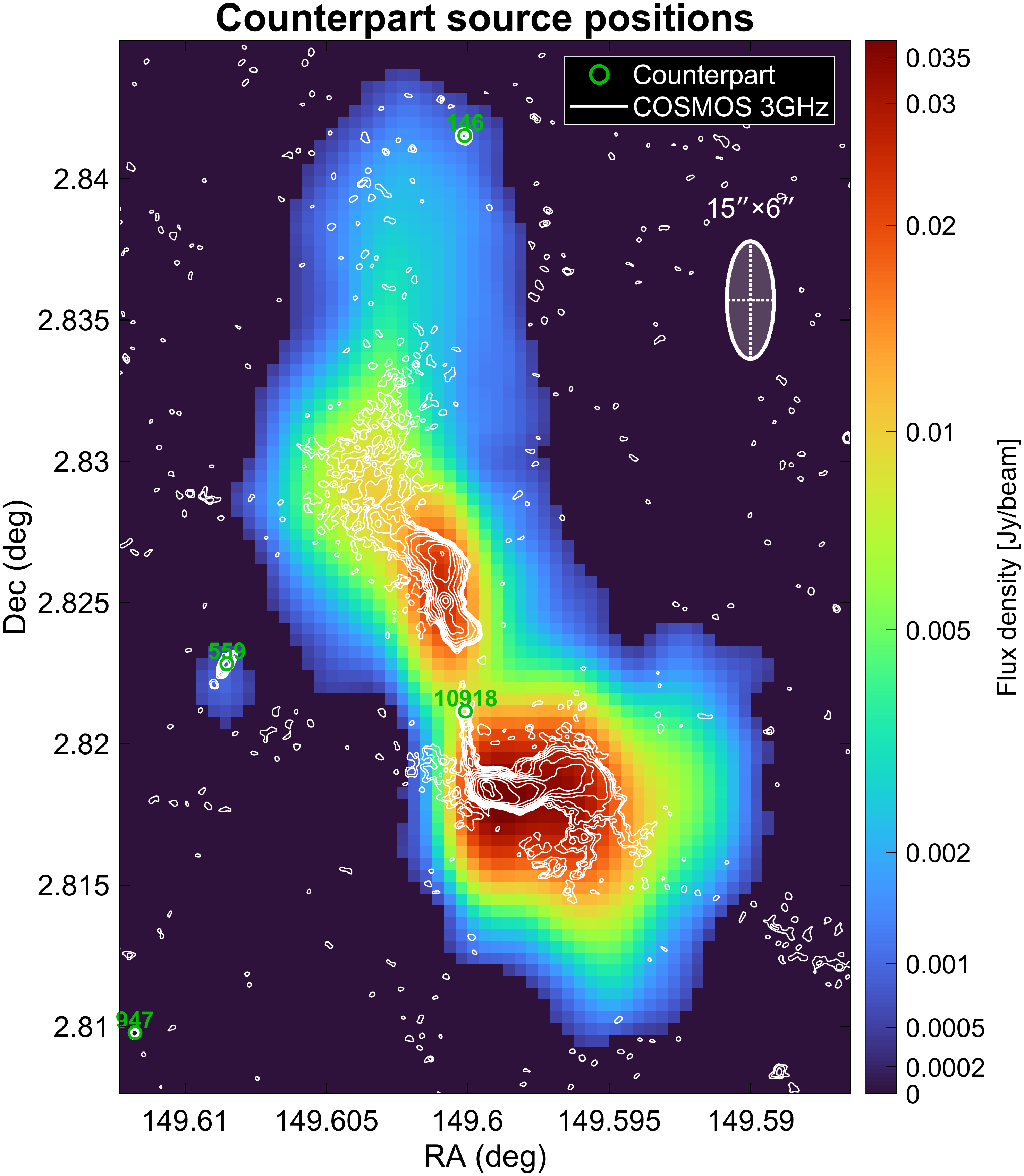}
  \caption{The source IDs shown in this panel (IDs: 146, 559, 947 and 10918) are taken from the VLA 3\,GHz Counterpart catalogue \citep{Smolcic2017a}.}
  \label{fig:Counterpart_only}
\end{subfigure}

\vspace{4mm}

\begin{subfigure}[t]{0.49\textwidth}
  \centering
  \includegraphics[width=\linewidth]{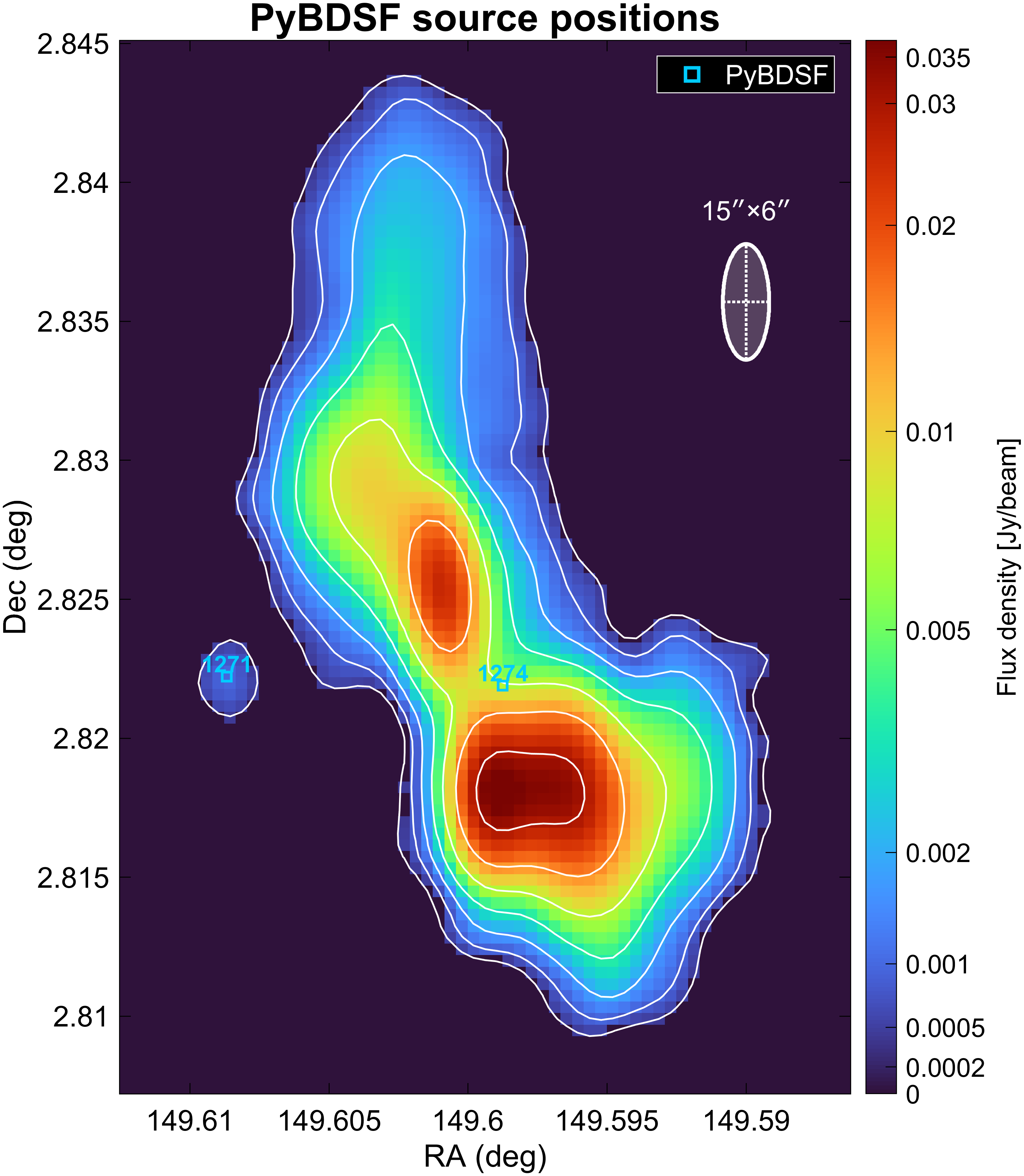}
  \caption{The sources identified in this panel (IDs: 1271 and 1274) were detected using the PyBDSF source-finding software \citep{Mohan2015}.}
  \label{fig:PyBDSF_only}
\end{subfigure}
\hfill
\begin{subfigure}[t]{0.49\textwidth}
  \centering
  \includegraphics[width=\linewidth]{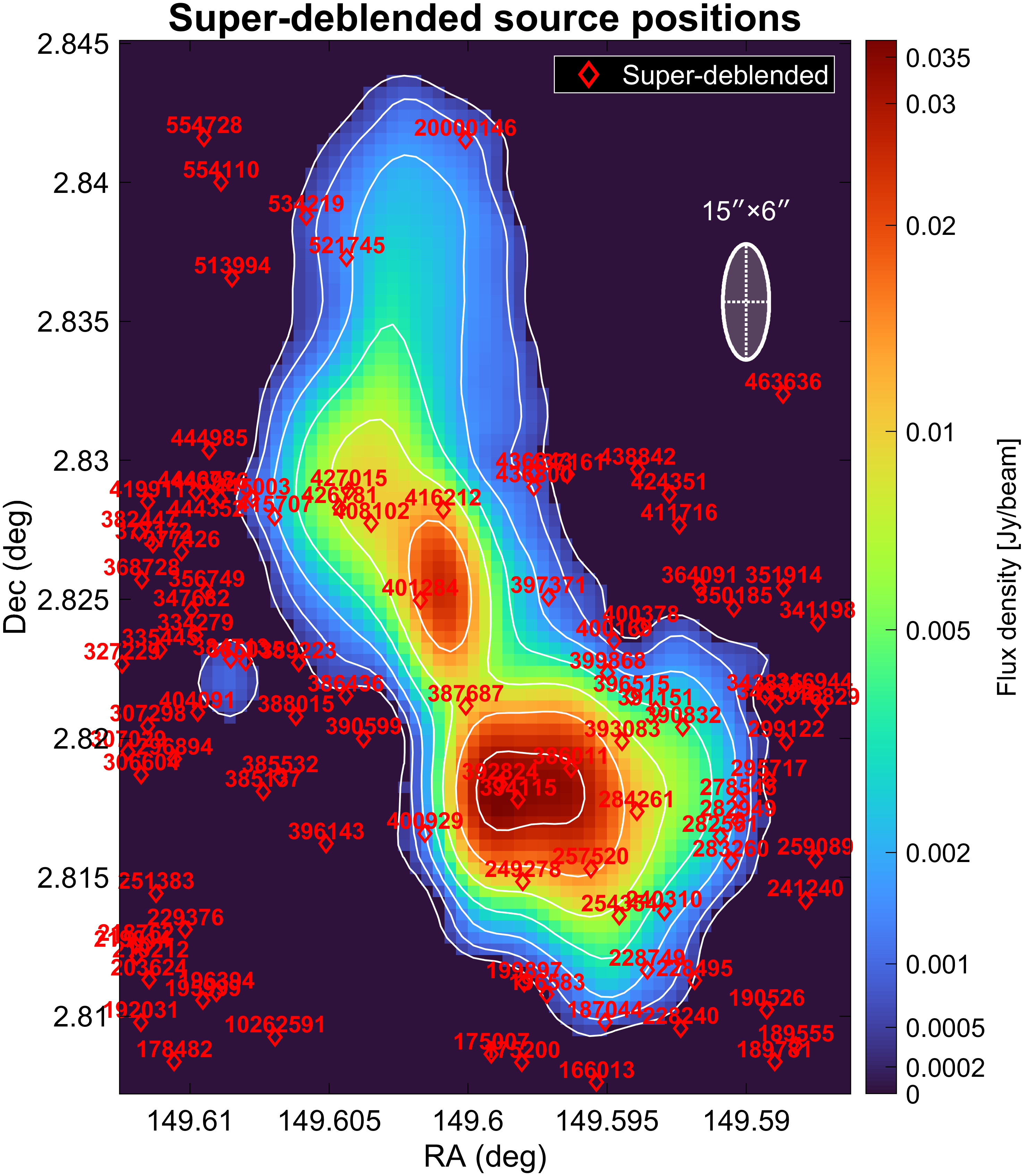}
  \caption{All sources shown in this panel are taken from the Super-deblended catalogue \citep{Shuowen2018,Liu2018}.}
  \label{fig:SuperDeblend_only}
\end{subfigure}

\caption{Cross-matching example for the same LOFAR source using different catalogues. Panels (a), (c), and (d) show sources overlaid on the LOFAR 144\,MHz image, while panel (b) shows sources overlaid on the COSMOS 3\,GHz image.}
\label{fig:LOFAR_crossmatch_all}
\end{figure*}

\begin{figure}[ht]
    \centering
    \includegraphics[width=\columnwidth]{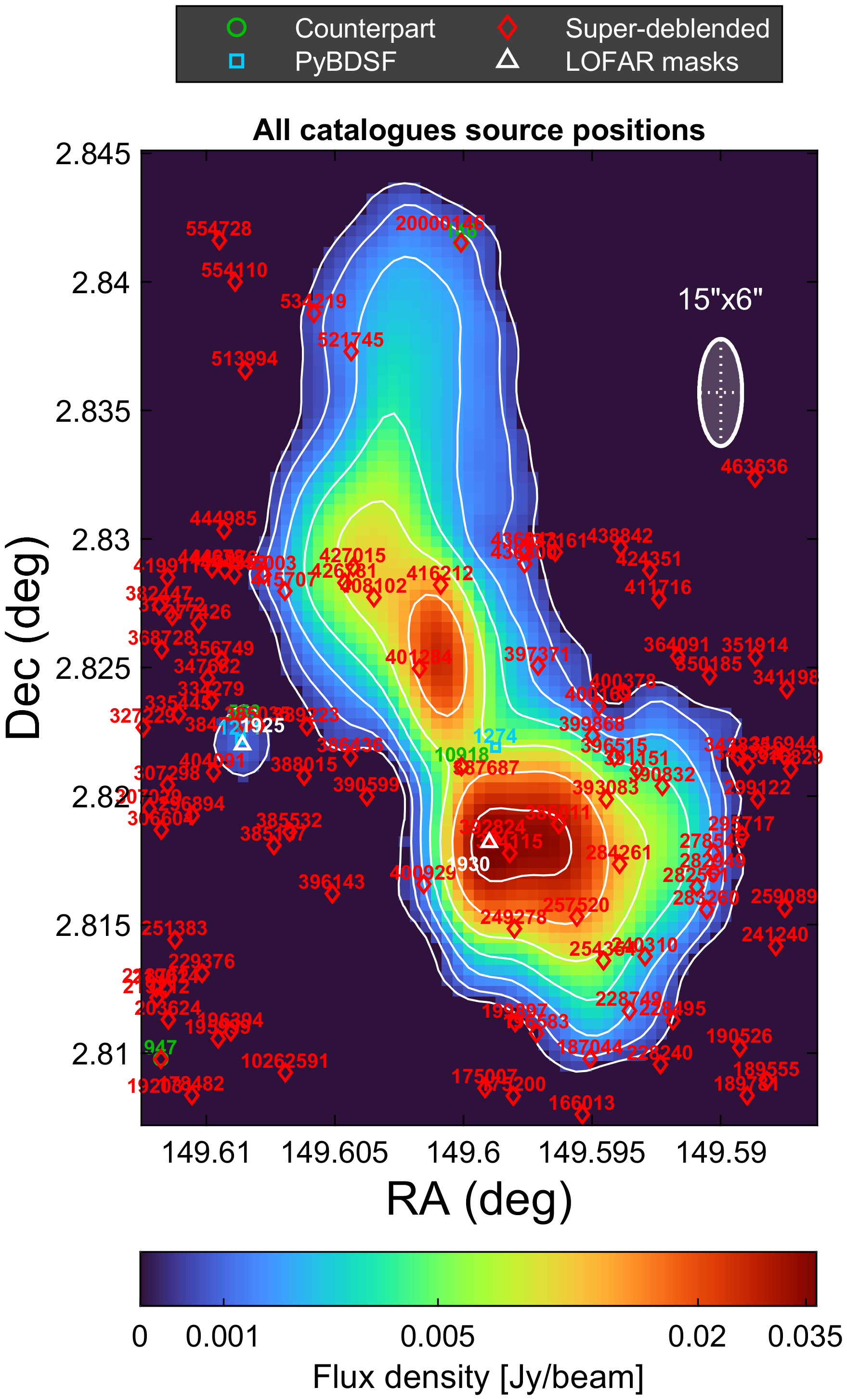}
    \caption{Cross-matching example for the same LOFAR source using all catalogues simultaneously. The background shows the LOFAR 144\,MHz image masked at the $4.5\sigma$ level (450~$\mu$Jy~beam$^{-1}$). Markers indicate sources from the Counterpart, Super-deblended, PyBDSF and LOFAR mask catalogues. The synthesised beam ($15^{\prime\prime} \times 6^{\prime\prime}$) is shown in the top-right corner.}
    \label{fig:LOFAR_crossmatch_appendix}
\end{figure}

An example of the full cross-matching procedure is shown in Fig.~\ref{fig:LOFAR_crossmatch_all} and Fig.~\ref{fig:LOFAR_crossmatch_appendix}. These figures illustrate how the same LOFAR source is represented in the different catalogues used in this work. In this example, the LOFAR mask catalogue identifies two sources (IDs 1930 and 1925; Fig.~\ref{fig:LOFAR_only}). The PyBDSF catalogue also detects two components (IDs 1271 and 1274; Fig.~\ref{fig:PyBDSF_only}), although their peak-flux pixels differ slightly because PyBDSF fits Gaussian components rather than defining the centre at the peak-flux pixel.

The VLA 3\,GHz Counterpart catalogue detects four sources within the same region (IDs 146, 559, 947 and 10918; Fig.~\ref{fig:Counterpart_only}). In contrast, the Super-deblended catalogue identifies a larger number of sources inside the LOFAR emission area (Fig.~\ref{fig:SuperDeblend_only}), indicating that the integrated LOFAR flux may include contributions from several distinct components.

For the extended LOFAR source with ID 1930, the nearest Counterpart object within the mask is source 10918, whose coordinates are therefore adopted as the reference position. The integrated flux density is obtained by summing all pixel values within the mask and dividing by the number of pixels per synthesised beam, $45.32~{\rm pixels~beam^{-1}}$, derived from the synthesised beam axes $\theta_{\mathrm{maj}}=15^{\prime\prime}$, $\theta_{\mathrm{min}}=6^{\prime\prime}$ and pixel scale $\delta=1.5^{\prime\prime}\,{\rm pixel}^{-1}$, following $N_{\mathrm{pix/beam}} = \pi\theta_{\mathrm{maj}}\theta_{\mathrm{min}}/(4\ln2\,\delta^2)$. The mask for source 1930 encompasses $N_{\rm pix}=1962$ pixels, with a summed pixel brightness of $11.25~{\rm Jy~beam^{-1}}$, yielding a raw integrated flux density of $S_{144}=248.3~{\rm mJy}$.

Using the reference position of source 10918, the closest Super-deblended source inside the mask is identified as source 387687, which is retained as the central component. The remaining 36 Super-deblended sources detected inside the mask are treated as secondary components, and their 144\,MHz flux densities are subtracted from the raw LOFAR mask flux, with a floor of zero.

Because the VLA counterpart ID\,10918 belongs to the set of sources for which the LOFAR mask flux is adopted as the final measurement, the resulting flux density for source 1930 is $S_{144} = 34.7$\,mJy. The combined cross-matching of all catalogues is illustrated in Fig.~\ref{fig:LOFAR_crossmatch_appendix}, where the LOFAR masked image is shown together with the matched sources from the Counterpart, Super-deblended and PyBDSF catalogues. The final cross-matched catalogue obtained through this procedure forms the basis of the source sample presented in Table~\ref{tab:lofar_catalog} and is used for all subsequent RSED calculations.

As a complementary example, source~1925 (to the left of source~1930 in Fig.~\ref{fig:LOFAR_crossmatch_all}) is compact and unresolved ($N_{\rm pix}=26$). Two Super-deblended sources \citep{Shuowen2018,Liu2018} are found within its mask --- IDs~384713 and 385035, at separations of $3.1^{\prime\prime}$ and $3.4^{\prime\prime}$ from the LOFAR centroid, respectively. Using the coordinates of VLA~3\,GHz counterpart ID~559, source~384713 is identified as the central component and source~385035 is treated as a secondary contaminant whose 144\,MHz flux density is subtracted from the integrated LOFAR emission, yielding $S_{144} = 0.39$\,mJy for source~1925.

\section{BPL fitting procedure, binned radio SED statistics, and IRRC redshift-bin properties}
\label{app:rsedbinstatistics}

\subsection{Break-frequency grid-search selection}
\label{app:breakselection}

\begin{figure}[h]
\centering
\includegraphics[width=\columnwidth]{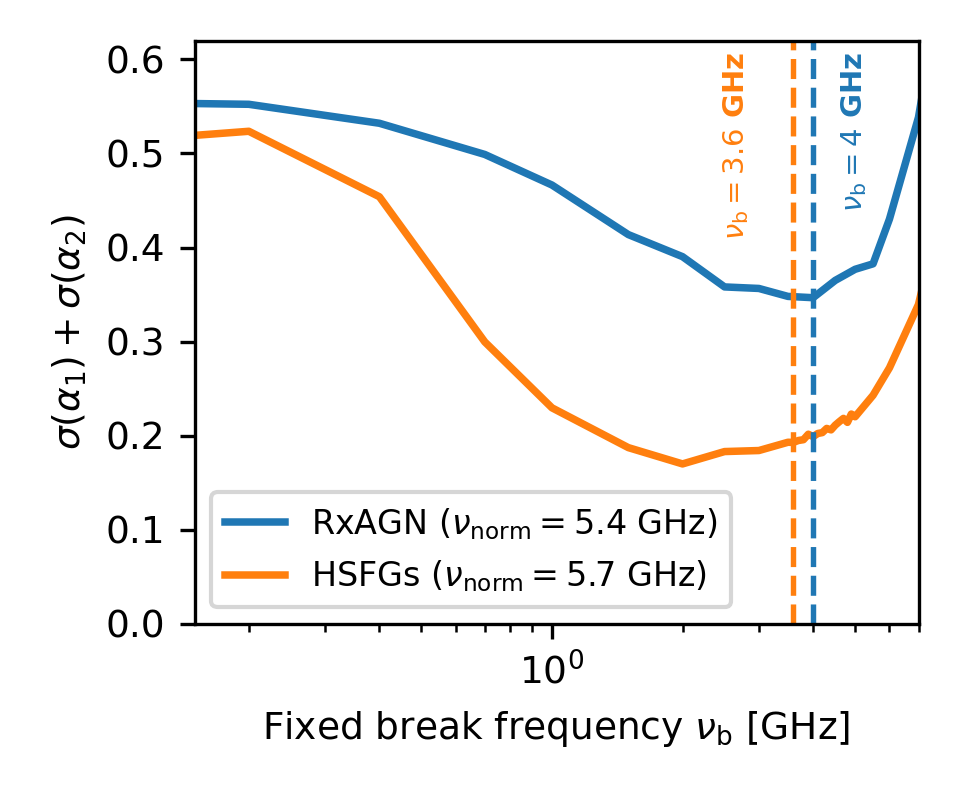}
\caption{Break-frequency grid-search selection for RxAGN and HSFGs at the adopted $\nu_{\rm norm}$. The minimum of $\sigma(\alpha_1)+\sigma(\alpha_2)$ defines the optimal $\nu_{\rm b}$ for each population (dashed lines).}
\label{fig:break_selection}
\end{figure}

For each population, the adopted break frequency is selected by scanning a discrete grid of candidate $\nu_{\rm b}$ values at the population's adopted normalisation frequency $\nu_{\rm norm}$ and identifying the value that minimises the combined posterior width $\sigma(\alpha_1)+\sigma(\alpha_2)$. Fig.~\ref{fig:break_selection} shows this selection curve for both populations, yielding $\nu_{\rm b}=4.0$\,GHz for RxAGN and $\nu_{\rm b}=3.6$\,GHz for HSFGs.

\subsection{Broken power-law MCMC fitting and adopted spectral parameters}
\label{app:bplfitting}

\begin{figure*}[ht]
\centering
\begin{subfigure}[t]{0.49\textwidth}
    \includegraphics[width=\textwidth]{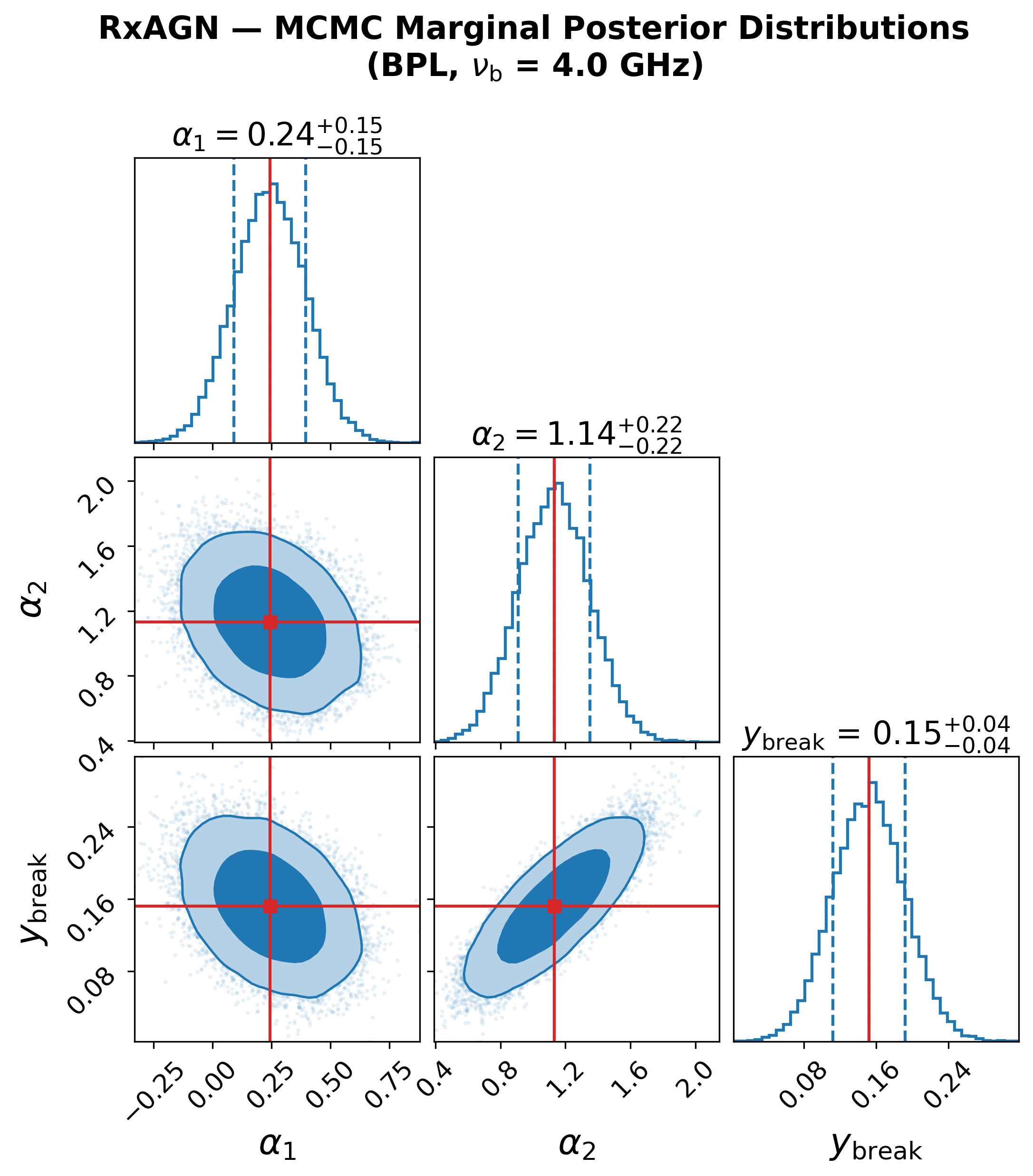}
    \caption{RxAGN — $\nu_{\rm b}=4.0$\,GHz.}
\end{subfigure}
\hfill
\begin{subfigure}[t]{0.49\textwidth}
    \includegraphics[width=\textwidth]{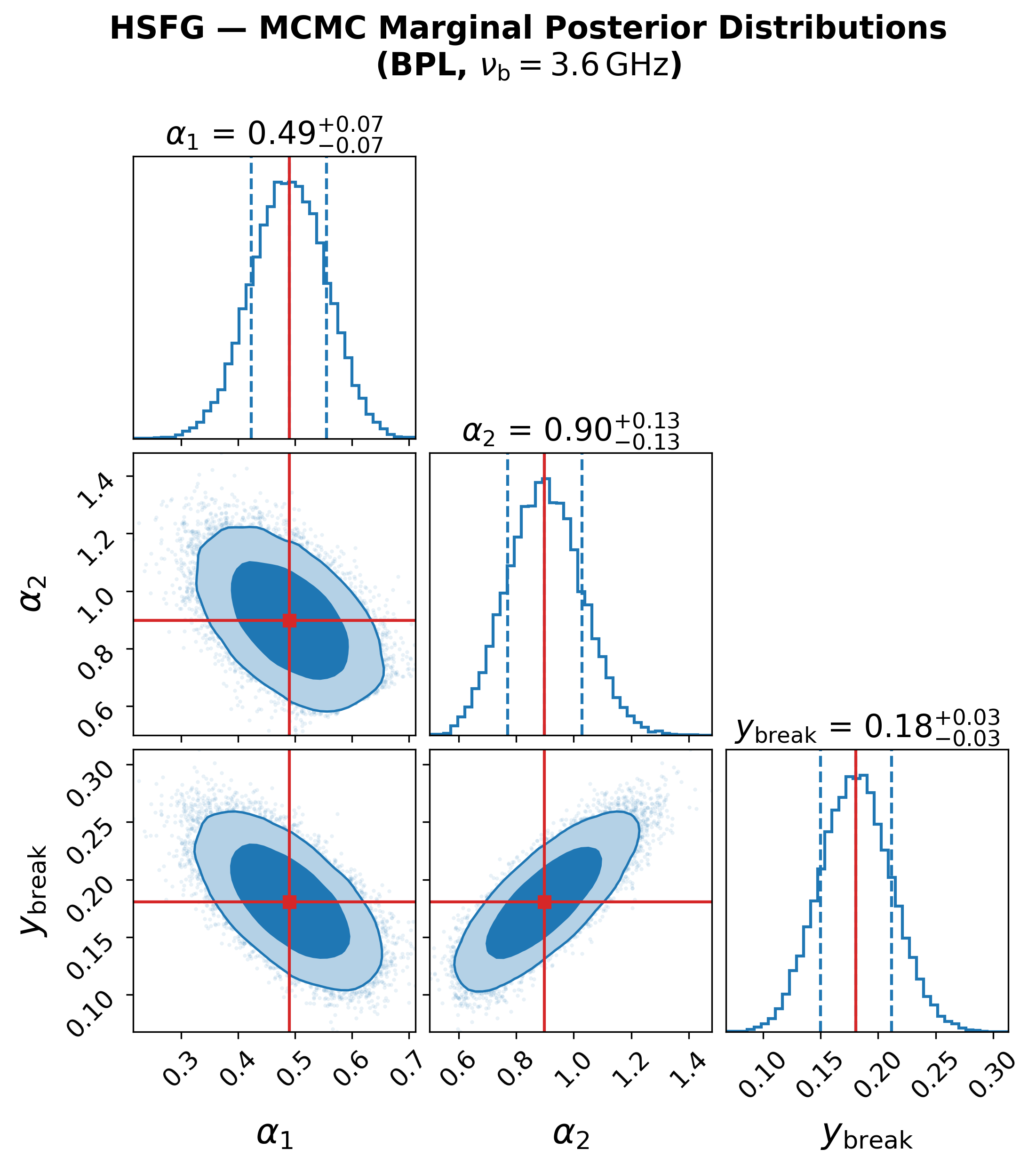}
    \caption{HSFGs — $\nu_{\rm b}=3.6$\,GHz.}
\end{subfigure}
\caption{Marginal posterior distributions of the BPL parameters $\alpha_1$, $\alpha_2$, and $y_{\rm break}$ for RxAGN (left) and HSFG (right), obtained from the MCMC fitting at the optimal fixed break frequency. Filled contours enclose 68 and 95 per cent of the posterior probability. Red lines mark the median values and dashed blue lines the 16th and 84th percentiles.}
\label{fig:mcmc_corner_bpl}
\end{figure*}

The spectral index parameters $\alpha_1$ and $\alpha_2$ adopted in this work are determined through a Bayesian MCMC fitting of a BPL model to the binned normalised log-flux densities of each population. The BPL is parametrised as
\begin{equation*} 
y(\nu) = 
\begin{cases} 
y_{\rm b} - \alpha_1\,\log_{10}(\nu/\nu_{\rm b}), & \nu \le \nu_{\rm b}, \\ 
y_{\rm b} - \alpha_2\,\log_{10}(\nu/\nu_{\rm b}), & \nu > \nu_{\rm b}, \end{cases} \end{equation*} 
where $y=\log_{10}(S/S_{\rm norm})$ is the normalised log-flux density and $\nu_{\rm b}$ is the break frequency. Sampling is performed with the \textsc{emcee} affine-invariant ensemble sampler \citep{ForemanMackey2013}, using 64 walkers and 10\,000 steps with a 2\,500-step burn-in and a thinning factor of 20.

For both RxAGN and HSFGs, frequency bins containing upper limits are treated via a Kaplan–Meier survival estimator followed by a Weibull maximum-likelihood fit to the resulting survival function, whose resulting mean and uncertainty enter the MCMC likelihood directly. As shown in Sect.~\ref{app:breakselection}, the break frequency $\nu_{\rm b}$ is determined by scanning a discrete grid of candidate values from 0.1 to 10 GHz and selecting the one that minimises the combined posterior width $\sigma_{\alpha_1}+\sigma_{\alpha_2}$. At each of the 19 (RxAGN) or 31 (HSFGs) candidate break frequencies, the same MCMC procedure is repeated with 32 walkers and 3\,000 steps (750-step burn-in, thinning factor of 15), yielding $\sim$4\,800 independent posterior samples per grid point. The consistency range on $\nu_{\rm b}$ is defined as the range of break frequencies for which both $\alpha_1$ and $\alpha_2$ deviate by less than $0.5\sigma$ from their values at the optimal break.

The resulting marginal posterior distributions are shown in Fig.~\ref{fig:mcmc_corner_bpl}. Both populations yield well-constrained, near-Gaussian posteriors. For RxAGN the adopted values are $\alpha_1=0.24^{+0.15}_{-0.15}$ and $\alpha_2=1.14^{+0.22}_{-0.22}$, and for HSFG $\alpha_1=0.49^{+0.07}_{-0.07}$ and $\alpha_2=0.90^{+0.13}_{-0.13}$.

\subsection{Binned statistics}
\label{app:binned_stats}

Tables~\ref{tab:bins_rsed_agn} and~\ref{tab:bins_rsed_sfg} list the LOFAR 144\,MHz binned measurements used to construct the radio spectral energy distributions of the two populations analysed in this work. For each bin we report the representative rest-frame frequency, the total number of sources, the mean normalised log-flux density and its associated uncertainty (STD), with source counts separated into detections and upper limits. These values correspond to the LOFAR 144\,MHz binned measurements (blue means) used in the construction of the average RSEDs shown in Fig.~\ref{fig:rxagn_rsed} and Fig.~\ref{fig:agn_models} for AGN, and Fig.~\ref{fig:hsfg_rsed} and Fig.~\ref{fig:sfg_models} for HSFGs.

\subsection{Parametric model comparison}
\label{app:model_comparison}

Table~\ref{tab:model_stats} lists the model selection statistics for the five parametric radio SED models evaluated on the same $N_{\rm bins}$ binned mean log-flux densities: BPL, SPL, curved polynomial (Curved), SSA-based model, and the \citet{Pacholczyk1977} SSA model. Table~\ref{tab:model_matrix_agn} provides a full pairwise comparison via $\Delta X_{ij} = X_i - X_j$ for both $\Delta\mathrm{AIC}$ and $\Delta\mathrm{BIC}$, for both RxAGN and HSFGs; a positive entry indicates that the column model is preferred, and shaded cells ($|\Delta|<2$) mark statistically indistinguishable models \citep{Burnham2002}.

\begin{table}[h]
\caption{Model selection statistics for RxAGN ($N=20$, upper) and HSFG ($N=18$, lower). $n_p$: number of free parameters; $\chi^2_\nu$: reduced chi-squared; AIC$\,=\chi^2+2n_p$; BIC$\,=\chi^2+n_p\ln N$. Bold: lowest value per column per population.}
\label{tab:model_stats}
\centering
\small
\setlength{\tabcolsep}{4pt}
\renewcommand{\arraystretch}{1.15}
\begin{tabular}{lccccc}
\hline\hline
Model & $n_p$ & $\chi^2$ & $\chi^2_\nu$ & AIC & BIC \\
\hline
\multicolumn{6}{l}{\textit{RxAGN}} \\
\hline
BPL        & 3 &  0.53 & 0.031 & \textbf{6.53}  & \textbf{9.52}  \\
SPL        & 1 & 23.20 & 1.221 & 25.20 & 26.19 \\
Curved     & 2 &  3.76 & 0.209 & 7.76  & 9.75  \\
SSA        & 2 & 15.66 & 0.870 & 19.66 & 21.65 \\
Pacholczyk & 2 & 14.77 & 0.821 & 18.77 & 20.76 \\
\hline
\multicolumn{6}{l}{\textit{HSFG}} \\
\hline
BPL        & 3 &  3.46 & 0.231 & 9.46  & 12.13 \\
SPL        & 1 & 23.80 & 1.400 & 25.80 & 26.69 \\
Curved     & 2 &  5.22 & 0.327 & \textbf{9.22}  & \textbf{11.01} \\
SSA        & 2 & 13.43 & 0.839 & 17.43 & 19.21 \\
Pacholczyk & 2 & 14.35 & 0.897 & 18.35 & 20.13 \\
\hline
\end{tabular}
\end{table}

\begin{table}[h]
\renewcommand{\arraystretch}{1.4}
\centering
\caption{Binned measurements used to construct the low-frequency part of the AGN RSED using the LOFAR 144\,MHz data. The table reports the 144\,MHz binned points (blue means) shown in Fig.~\ref{fig:rxagn_rsed} and Fig.~\ref{fig:agn_models}. Columns report the bin index, the representative rest-frame frequency $\nu_{\rm bin}$ (GHz), the total number of sources per bin $N$, the mean normalised log-flux density and the associated uncertainty. Source counts are given as $N^{N_{\rm det}}_{N_{\rm UL}}$, where the superscript and subscript denote the number of detections and upper limits, respectively.}
\label{tab:bins_rsed_agn}
\begin{tabular}{ccccc}
\hline
Bin & $\nu_{\rm bin}$ (GHz) & $N$ & \shortstack{Mean normalised\\log-flux} & STD \\
\hline
1 & 0.2032 & $20^{13}_{7}$    & 0.5245 & 0.3512 \\
2 & 0.2640 & $91^{54}_{37}$   & 0.0611 & 0.7897 \\
3 & 0.3245 & $135^{68}_{67}$  & 0.3732 & 0.5310 \\
4 & 0.3974 & $177^{57}_{120}$ & 0.4332 & 0.3961 \\
5 & 0.4932 & $110^{38}_{72}$  & 0.3103 & 0.4813 \\
6 & 0.6120 & $140^{83}_{57}$  & 0.4094 & 0.3843 \\
7 & 0.7718 & $181^{89}_{92}$  & 0.3624 & 0.4851 \\
\hline
\end{tabular}
\end{table}

\begin{table}[h]
\renewcommand{\arraystretch}{1.4}
\centering
\caption{Same as Table~\ref{tab:bins_rsed_agn} but for the SFG RSED (blue means in Fig.~\ref{fig:hsfg_rsed} and Fig.~\ref{fig:sfg_models}).}
\label{tab:bins_rsed_sfg}
\begin{tabular}{ccccc}
\hline
Bin & $\nu_{\rm bin}$ (GHz) & $N$ & \shortstack{Mean normalised\\log-flux} & STD \\
\hline
1 & 0.2570 & $10^{5}_{5}$    & 0.6904 & 0.1419 \\
2 & 0.3060 & $81^{15}_{66}$  & 0.6388 & 0.1171 \\
3 & 0.3881 & $123^{20}_{103}$& 0.6037 & 0.1674 \\
4 & 0.4752 & $65^{6}_{59}$   & 0.6749 & 0.1059 \\
5 & 0.6189 & $67^{13}_{54}$  & 0.5439 & 0.1737 \\
6 & 0.7839 & $112^{9}_{103}$ & 0.6315 & 0.0940 \\
\hline
\end{tabular}
\end{table}

\subsection{Redshift-bin properties of the IRRC}
\label{app:qTIR}

The table presented here lists the adaptive redshift bins used for the computation of the binned $q_{\mathrm{TIR}}$ medians shown in Fig.~\ref{fig:qtir}. The binning scheme follows the adaptive procedure, ensuring at least 21 sources per bin at $z<1$ and 14 at $z\geq1$, while allowing the bin width to vary with redshift.

Table~\ref{tab:bins_qtir_sfg} (SFG) corresponds to the maximum-likelihood fit described in Sect.~\ref{sec:qtir_hsfg}, $q_{\rm TIR}(z) = (2.62 \pm 0.04)(1+z)^{-0.24 \pm 0.03}$, with median $\tilde{q}_{\rm TIR}$ ranging from 2.625 in the lowest bin ($z_{\rm center}=0.114$) to 1.894 in the highest bin ($z_{\rm center}=2.082$), spanning $0.029<z<3.203$.

\begin{table}[h]
\caption{Pairwise $\Delta\mathrm{AIC}_{ij}=\mathrm{AIC}_i-\mathrm{AIC}_j$ and $\Delta\mathrm{BIC}_{ij}=\mathrm{BIC}_i-\mathrm{BIC}_j$ for RxAGN and HSFGs. A positive entry means the column model is preferred over the row model; a negative entry means the row model is preferred. Shaded cells: $|\Delta|<2$ (statistically comparable). Curv = Curved; Pach = Pacholczyk.}
\label{tab:model_matrix_agn}
\centering
\footnotesize
\setlength{\tabcolsep}{8pt}
\renewcommand{\arraystretch}{1.15}
\begin{tabular}{lccccc}
\hline\hline
\multicolumn{6}{l}{\textit{RxAGN} — $\Delta\mathrm{AIC}_{ij} = \mathrm{AIC}_i - \mathrm{AIC}_j$} \\
\hline
 & BPL & SPL & Curv & SSA & Pach \\
\hline
BPL  & $\cdots$ & $-18.67$ & \cellcolor{gray!20}$-1.23$ & $-13.13$ & $-12.24$ \\
SPL  & $+18.67$ & $\cdots$ & $+17.44$ & $+5.54$ & $+6.43$ \\
Curv & \cellcolor{gray!20}$+1.23$ & $-17.44$ & $\cdots$ & $-11.90$ & $-11.01$ \\
SSA  & $+13.13$ & $-5.54$ & $+11.90$ & $\cdots$ & \cellcolor{gray!20}$+0.89$ \\
Pach & $+12.24$ & $-6.43$ & $+11.01$ & \cellcolor{gray!20}$-0.89$ & $\cdots$ \\
\hline
\multicolumn{6}{l}{\textit{RxAGN} — $\Delta\mathrm{BIC}_{ij} = \mathrm{BIC}_i - \mathrm{BIC}_j$} \\
\hline
 & BPL & SPL & Curv & SSA & Pach \\
\hline
BPL  & $\cdots$ & $-16.68$ & \cellcolor{gray!20}$-0.23$ & $-12.14$ & $-11.25$ \\
SPL  & $+16.68$ & $\cdots$ & $+16.44$ & $+4.54$ & $+5.43$ \\
Curv & \cellcolor{gray!20}$+0.23$ & $-16.44$ & $\cdots$ & $-11.90$ & $-11.01$ \\
SSA  & $+12.14$ & $-4.54$ & $+11.90$ & $\cdots$ & \cellcolor{gray!20}$+0.89$ \\
Pach & $+11.25$ & $-5.43$ & $+11.01$ & \cellcolor{gray!20}$-0.89$ & $\cdots$ \\
\hline
\multicolumn{6}{l}{\textit{HSFGs} — $\Delta\mathrm{AIC}_{ij} = \mathrm{AIC}_i - \mathrm{AIC}_j$} \\
\hline
 & BPL & SPL & Curv & SSA & Pach \\
\hline
BPL  & $\cdots$ & $-16.34$ & \cellcolor{gray!20}$+0.24$ & $-7.96$ & $-8.88$ \\
SPL  & $+16.34$ & $\cdots$ & $+16.57$ & $+8.37$ & $+7.45$ \\
Curv & \cellcolor{gray!20}$-0.24$ & $-16.57$ & $\cdots$ & $-8.20$ & $-9.12$ \\
SSA  & $+7.96$ & $-8.37$ & $+8.20$ & $\cdots$ & \cellcolor{gray!20}$-0.92$ \\
Pach & $+8.88$ & $-7.45$ & $+9.12$ & \cellcolor{gray!20}$+0.92$ & $\cdots$ \\
\hline
\end{tabular}
\end{table}

\begin{table}[h]
\ContinuedFloat
\centering
\footnotesize
\setlength{\tabcolsep}{8pt}
\renewcommand{\arraystretch}{1.15}
\begin{tabular}{lccccc}
\hline\hline
\multicolumn{6}{l}{\textit{HSFGs} — $\Delta\mathrm{BIC}_{ij} = \mathrm{BIC}_i - \mathrm{BIC}_j$} \\
\hline
 & BPL & SPL & Curv & SSA & Pach \\
\hline
BPL  & $\cdots$ & $-14.55$ & \cellcolor{gray!20}$+1.13$ & $-7.07$ & $-7.99$ \\
SPL  & $+14.55$ & $\cdots$ & $+15.68$ & $+7.48$ & $+6.56$ \\
Curv & \cellcolor{gray!20}$-1.13$ & $-15.68$ & $\cdots$ & $-8.20$ & $-9.12$ \\
SSA  & $+7.07$ & $-7.48$ & $+8.20$ & $\cdots$ & \cellcolor{gray!20}$-0.92$ \\
Pach & $+7.99$ & $-6.56$ & $+9.12$ & \cellcolor{gray!20}$+0.92$ & $\cdots$ \\
\hline
\end{tabular}
\end{table}

\begin{table}[h]
\caption{Adaptive redshift-bin statistics for the SFG population. Columns list the lower and upper redshift bounds of each bin, the bin centre, the total number of sources in the bin ($N_{\rm total}$), the median $\tilde{q}_{\mathrm{TIR}}$ and its uncertainty.}
\label{tab:bins_qtir_sfg}
\centering
\begin{tabular}{cccccc}
\hline\hline
$z_{\rm lo}$ & $z_{\rm up}$ & $z_{\rm center}$ & $N_{\rm total}$ & $\tilde{q}_{\mathrm{TIR}}$ & $\sigma_{\tilde{q}}$ \\
\hline
0.029 & 0.147 & 0.114 & 24 & 2.625 & 0.030 \\
0.166 & 0.218 & 0.180 & 21 & 2.503 & 0.050 \\
0.219 & 0.308 & 0.250 & 21 & 2.431 & 0.069 \\
0.309 & 0.367 & 0.350 & 21 & 2.480 & 0.057 \\
0.368 & 0.480 & 0.405 & 23 & 2.367 & 0.047 \\
0.480 & 0.664 & 0.575 & 22 & 2.196 & 0.064 \\
0.677 & 0.990 & 0.815 & 39 & 2.314 & 0.069 \\
1.008 & 1.217 & 1.143 & 14 & 2.136 & 0.092 \\
1.264 & 1.488 & 1.389 & 14 & 2.082 & 0.097 \\
1.504 & 1.813 & 1.599 & 14 & 2.213 & 0.189 \\
1.817 & 3.203 & 2.082 & 25 & 1.894 & 0.066 \\
\hline
\end{tabular}
\end{table}

\end{appendix}

\end{document}